\documentclass[aps,prd,reprint,superscriptaddress,preprintnumbers,nofootinbib,floatfix,longbibliography]{revtex4-2}
\usepackage[T1]{fontenc}
\usepackage[utf8]{inputenc}
\usepackage{amsmath,amssymb,bm,graphicx,booktabs}
\usepackage{xcolor}
\definecolor{linkblue}{RGB}{16,61,131}
\usepackage[colorlinks=true,citecolor=linkblue,linkcolor=linkblue,urlcolor=linkblue]{hyperref}
\graphicspath{{figures/}}
\newcommand{\dd}{\mathrm{d}}
\newcommand{\e}{\mathrm{e}}
\newcommand{\ii}{\mathrm{i}}
\newcommand{\Sch}{\mathrm{S}}
\newcommand{\ph}{\mathrm{ph}}
\newcommand{\loc}{\mathrm{loc}}
\newcommand{\RN}{\mathrm{RN}}
\newcommand{\absb}{\mathrm{abs}}
\newcommand{\geo}{\mathrm{geo}}
\newcommand{\thm}{\mathrm{th}}
\newcommand{\pair}[2]{\includegraphics[width=.486\linewidth]{#1}\hfill\includegraphics[width=.486\linewidth]{#2}}
\newcommand{\figtwo}[4]{\begin{figure*}[t]\centering\pair{#1}{#2}\caption{#3}\label{#4}\end{figure*}}
\newcommand{\figfour}[6]{\begin{figure*}[t]\centering\pair{#1}{#2}\par\smallskip\pair{#3}{#4}\caption{#5}\label{#6}\end{figure*}}
\begin{document}
\title{Particle dynamics, scattering and thermal effects around a noncommutative black hole with Lorentzian smearing}
\author{B. Santos}
\email{brunielly@fisica.ufmt.br}
\affiliation{Programa de Pós-graduação em Física, Instituto de Física, Universidade Federal de Mato Grosso, Cuiabá, Brasil}
\author{A. A. Ara\'ujo Filho}
\email{dilto@fisica.ufc.br}
\affiliation{Departamento de F\'isica, Universidade Federal da Para\'iba, Caixa Postal 5008, 58051--970, Jo\~ao Pessoa, Para\'iba, Brazil}
\affiliation{Departamento de F\'isica, Universidade Federal de Campina Grande, Caixa Postal 10071, 58429--900 Campina Grande, Para\'iba, Brazil}
\affiliation{Center for Theoretical Physics, Khazar University, 41 Mehseti Street, Baku, AZ-1096, Azerbaijan}
\author{A. F. Santos}
\email{alesandroferreira@fisica.ufmt.br}
\affiliation{Programa de Pós-graduação em Física, Instituto de Física, Universidade Federal de Mato Grosso, Cuiabá, Brasil}
\date{\today}

\begin{abstract}
Can two black holes of equal mass and shadow radius absorb different amounts of radiation? We compare a black hole sourced by a Lorentzian mass distribution with a Reissner--Nordstr\"om black hole. For a minimally coupled massless scalar, we prove that the smeared black hole has the larger absorption cross section in the limit of vanishing frequency. The excess increases monotonically with the smearing width. For $a=\sqrt{\pi\Theta}/M=0.40$, it amounts to $26.59\%$. For this pair the ordering reverses at finite frequency. The first crossing occurs at $M\omega\simeq0.08476$ and is governed by the monopole. Moreover, at a common temperature at infinity, the pressure of a massless gas evaluated at each photon sphere is $4.40\%$ lower for the smeared black hole. We derive the dispersion relation in terms of the conserved energy and canonical momenta and use it to study radial flight times and a screened interaction in the Born approximation. Finally, we obtain the leading shift of the weakly bound scalar frequencies and show that the corresponding fine structure correction to the discrete zero point energy is summable after Schwarzschild subtraction.
\end{abstract}
\maketitle

\section{Introduction}
A low frequency scalar wave and a light ray probe different regions of a black hole exterior. The absorption cross section of a minimally coupled massless scalar approaches the horizon area as the frequency tends to zero~\cite{thUnruh,thDas}. At high frequencies, the cross section oscillates about the capture area determined by the unstable circular null orbit~\cite{thSanchez,thDecanini}. For a Schwarzschild black hole, their ratio is $16/27$, independently of the mass. A second length scale allows this ratio to vary even when the angular size of the shadow is held fixed.

A natural way of introducing such a scale consists in replacing a point source by a smooth mass distribution. In the noncommutative geometry inspired Schwarzschild solution, a Gaussian distribution gives rise to an exponentially small correction far from the source~\cite{ncNSS,ncReview}. A Lorentzian distribution, on the other hand, leaves a power law correction~\cite{ncNozari,ncAnacleto,ncCampos}. The same arctangent mass function arises in nonlinear electrodynamics~\cite{ncDym} and in a nonlocal formulation of gravity~\cite{ncNicolini,ncFu,ncSui}. In this work, the smearing is prescribed at the level of the source. We assume minimal coupling for the test scalar and for light. The two massless probes therefore share a null cone in the geometric optics limit. This choice is important when comparing the metric with solutions supported by nonlinear electrodynamics~\cite{ncPaula}.

Anacleto \textit{et al.}~\cite{ncAnacleto} showed that Lorentzian smearing reduces the low frequency absorption cross section. Campos \textit{et al.}~\cite{ncCampos} examined the corresponding quasinormal frequencies and shadow. These calculations employed the leading exterior correction, proportional to $\sqrt{\Theta}/r^2$. Further applications include scattering in the presence of a global monopole~\cite{ncMonopole}, lensing and thermodynamics~\cite{ncProperties}, particle creation~\cite{ncParticles}, neutrino propagation~\cite{ncNeutrino} and the optical appearance of an accretion disk~\cite{ncDisk}. The complete arctangent profile also enters the scalar scattering problem for regular black holes~\cite{ncWan}. In this regard, de Paula \textit{et al.}~\cite{ncPaula} emphasized the role of the horizon area as an independent check of the numerical solution at low frequencies. Its distinction from the leading exterior becomes particularly relevant close to the limiting mass~\cite{ncHBAR}.

The $1/r^2$ term admits a simple interpretation in terms of an effective squared charge. At this order, a neutral test field propagates on a Reissner--Nordstr\"om geometry. If the electric charge is adjusted to reproduce the shadow of the full Lorentzian solution at the same mass, does it also reproduce the area measured in scalar absorption? Macedo and Crispino~\cite{macedoMatched} found that Bardeen and Reissner--Nordstr\"om black holes with the same capture area can have different absorption spectra at low frequencies. A related comparison for the Ay\'on-Beato--Garc\'ia solution revealed close agreement over a broad frequency range~\cite{paulaABG}. In the present case, a monotonic function of the mass outside a sphere determines which horizon is larger. We use this property to establish the ordering analytically and then examine how it changes with frequency.

A complementary description follows from the optical and mechanical correspondence for light and massive particles~\cite{mdrEvans,mdrMatter,mdrJacobi}. The relation between energy and momentum has been used to investigate thermal radiation in higher derivative electrodynamics~\cite{mdrElectro}, Lorentz violating theories~\cite{mdrReservoir,mdrPetrov} and rainbow gravity~\cite{mdrRainbow}. For a curved background, the choice of observer and the spatial volume element enter the counting of modes~\cite{mdrMassless,mdrWorm,thOptical}. These issues are particularly transparent in static spacetimes, as illustrated by studies of traversable wormholes~\cite{mdrBWorm}, Kalb--Ramond black holes~\cite{mdrKR} and bumblebee gravity~\cite{mdrBumblebee,mdrScattering}.

We extend the optical, scattering and statistical treatment of Ref.~\cite{mdrBumblebee} to the full Lorentzian profile. As the width increases, both the horizon and the photon sphere move inward. We show that this displacement reverses the response of the radiation pressure to smearing when the observation point follows the photon sphere. We also examine how the same exterior correction enters the weakly bound spectrum and the discrete contribution to the Casimir energy~\cite{vacMuniz,vacBaumann}. We use $G=c=\hbar=k_{\rm B}=1$ and the signature $(-,+,+,+)$.

\section{The Lorentzian mass distribution}

\label{sec:geometry}

Let us consider $b=\sqrt{\pi\Theta}$, where $\Theta$ has dimensions of area. The mass density and the mass enclosed within the areal radius $r$ read~\cite{ncNozari,ncCampos,ncNicolini}
\begin{align}
 \rho_\Theta(r)&=\frac{Mb}{\pi^2(r^2+b^2)^2},\\
 m_\Theta(r)&=4\pi\int_0^r \rho_\Theta(s)s^2\,\dd s \notag\\
 &=\frac{2M}{\pi}\left(\arctan\frac{r}{b}-\frac{br}{r^2+b^2}\right).
 \label{eq:mass}
\end{align}
The normalization $m_\Theta(\infty)=M$ fixes the ADM mass. The choice of radial pressure $p_r^{\rm src}=-\rho_\Theta$ gives $g_{tt}g_{rr}=-1$ after normalizing $t$ at infinity. Stress conservation then gives $p_\perp^{\rm src}=-\rho_\Theta-r\rho_\Theta'/2$. The line element is
\begin{equation}
 \dd s^2=-f\,\dd t^2+\frac{\dd r^2}{f}+r^2\dd\Omega^2,
 \qquad f=1-\frac{2m_\Theta(r)}{r},
 \label{eq:metric}
\end{equation}
where $\dd\Omega^2=\dd\theta^2+\sin^2\theta\,\dd\varphi^2$.
For $b>0$, the central expansion is $f=1-8Mr^2/(3\pi b^3)+O(r^4)$. For fixed $r>0$, the limit $b\to0$ recovers $f_{\Sch}=1-2M/r$.

We write $x=r/M$, $a=b/M$, $u(x,a)=m_\Theta/M$ and $F(x,a)=f(Mx)$. Subscripts on these functions denote partial derivatives. With $\eta=8a/\pi$, the exterior expansion takes the form
\begin{equation}
F=1-\frac{2}{x}+\frac{\eta}{x^2}
-\frac{2\eta a^2}{3x^4}+O(a^5/x^6).
 \label{eq:tail}
\end{equation}
The first three terms give the lapse used in Refs.~\cite{ncAnacleto,ncCampos,ncProperties,ncNeutrino}. Its horizons are $x_\pm^{\rm tail}=1\pm\sqrt{1-\eta}$. The full mass function determines all the numerical results below, except where the expansion is explicitly indicated.

\figtwo{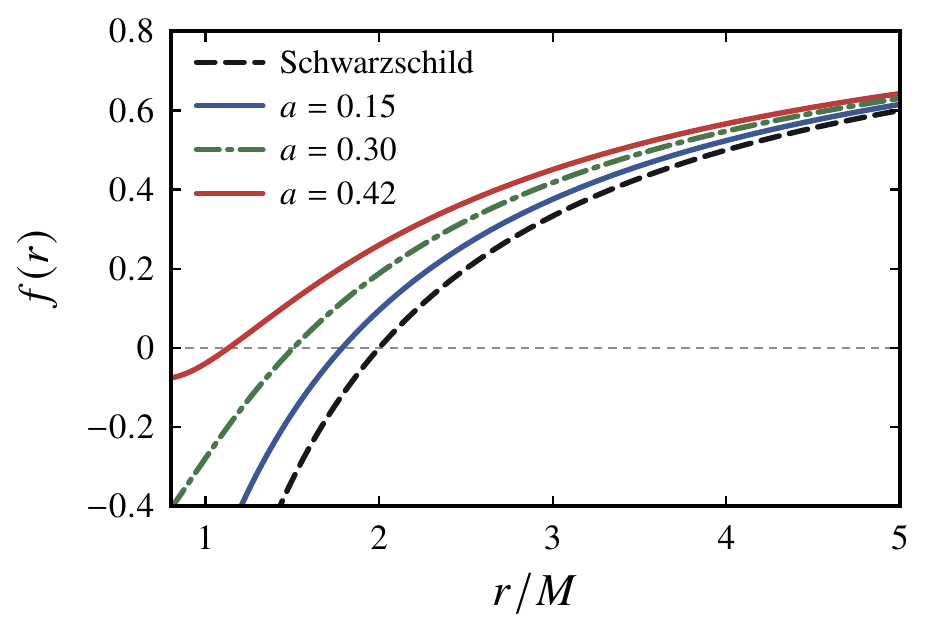}{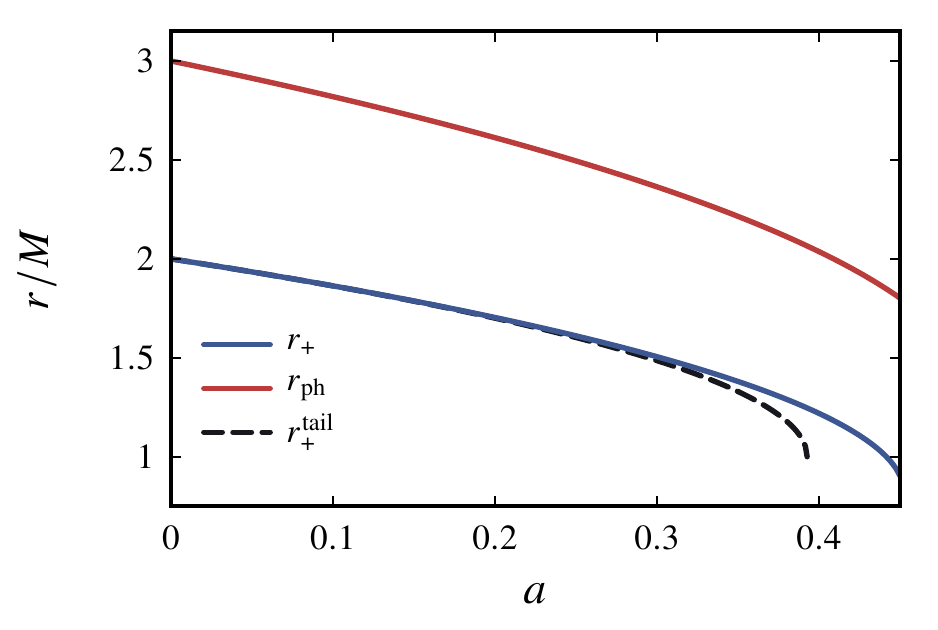}{(i) Metric function for four smearing widths. (ii) Outer horizon and photon sphere of the full solution. The dashed curve gives the outer horizon of the leading exterior approximation.}{fig:geometry}

\subsection{Horizon and circular null orbit}
Let $h=r_+/M$ be the largest zero of $F$. The two horizons coincide when $F=F_x=0$. In terms of $y=x/a$, the positive extremal root obeys
\begin{equation}
 \arctan y-\frac{y}{1+y^2}=\frac{2y^3}{(1+y^2)^2}.
\end{equation}
We find $y_{\rm e}=1.82525564$, $a_{\rm e}=0.45216736$ and $h_{\rm e}=0.82532103$, in agreement with Refs.~\cite{ncSui,ncHBAR}. The approximation in Eq.~\eqref{eq:tail} through $x^{-2}$ places extremality at $a=\pi/8$. Figure~\ref{fig:geometry} illustrates the difference. For instance, $a=0.42$ still gives a simple outer horizon at $h=1.13313$.

The null effective potential per unit squared angular momentum is $f/r^2$. Its maximum fixes $c_{\ph}=r_{\ph}/M$ and the critical impact parameter $b_c$ through
\begin{equation}
 c_{\ph}=3u(c_{\ph},a)-c_{\ph}u_x(c_{\ph},a),
 \qquad \frac{b_c}{M}=\frac{c_{\ph}}{\sqrt{F(c_{\ph},a)}} .
 \label{eq:photon}
\end{equation}
The maximum is unique outside a simple outer horizon. Indeed, $H=3u-xu_x-x$ is positive at $h$ and tends to $-\infty$ at infinity. Its derivative $H_x=16ax^4/[\pi(x^2+a^2)^3]-1$ decreases for $x>\sqrt{2}a$, which includes the entire exterior.

For $\Theta/M^2=0.03$, the leading lapse gives $b_c/M=4.35966$, corresponding to the $16.1\%$ reduction reported in Ref.~\cite{ncDisk}. With Eq.~\eqref{eq:mass}, we obtain $b_c/M=4.37203$, a reduction of $15.86\%$ relative to $3\sqrt{3}$. The two values are close even though the horizon radii already differ by $0.0223M$.

\begin{table}[t]
\caption{Geometry and radial flight times for the same ADM mass. Both signals propagate from $3M$ to $20M$. The last column corresponds to a particle with $m/E=0.8$.}
\label{tab:geo}
\centering
\begin{ruledtabular}
\begin{tabular}{ccccccc}
$a$ & $h$ & $c_{\ph}$ & $b_c/M$ & $8\pi MT_H$ & $t_\gamma/M$ & $t_m/M$\\
\hline
0    &2.0000&3.0000&5.1962&1.0000&22.7807&31.8792\\
0.15 &1.7873&2.7200&4.8369&0.9871&22.4388&31.5783\\
0.30 &1.5056&2.3639&4.3957&0.9142&22.1304&31.3117\\
0.42 &1.1331&1.9525&3.9214&0.6285&21.9042&31.1195
\end{tabular}
\end{ruledtabular}
\end{table}

\section{Modified dispersion relation and radial propagation}
\label{sec:mdr}

For the action $-m\int\dd\tau$, take the coordinate time as the evolution parameter. The radial Lagrangian is $\mathcal L=-m\sqrt{f-\dot r^2/f}$. Its canonical momentum is $p_r=m\dot r/(f\sqrt{f-\dot r^2/f})$, and the conserved energy is $E=mf/\sqrt{f-\dot r^2/f}$. The Legendre transform gives $E=p_r\dot r-\mathcal L$ and $\dot r=f^2p_r/E$. In this sense, $E^2-f^2p_r^2=m^2f$ for radial motion. For arbitrary motion the mass shell condition $g^{\mu\nu}p_\mu p_\nu=-m^2$, with $p_t=-E$, gives~\cite{mdrEvans,mdrJacobi,mdrKR,mdrBumblebee}
\begin{equation}
 E^2=f^2p_r^2+f\left(m^2+\frac{J^2}{r^2}\right),
 \qquad J^2=p_\theta^2+\frac{p_\varphi^2}{\sin^2\theta}.
 \label{eq:mdr}
\end{equation}
In this sense, $V_{\rm geo}=f(m^2+J^2/r^2)$ determines the radial turning points. At a common radius, $F_a=8x^2/[\pi(x^2+a^2)^2]>0$ raises this potential, consistently with the timelike orbits discussed in Ref.~\cite{ncSui}. To first order in $a$, the change in $E^2$ at fixed canonical momenta is
\begin{equation}
 \delta E^2=\frac{\eta}{x^2}
 \left(2f_{\Sch}p_r^2+m^2+\frac{J^2}{r^2}\right)+O(a^2).
\end{equation}
A static observer measures $\epsilon=E/\sqrt f$, $p_{\hat r}=\sqrt f\,p_r$ and $p_\perp=J/r$. In this frame $\epsilon^2=m^2+p_{\hat r}^2+p_\perp^2$. The modification in Eq.~\eqref{eq:mdr} therefore concerns the relation between Killing energy and coordinate momenta. This distinction fixes both the optical index and the density of states.

\figfour{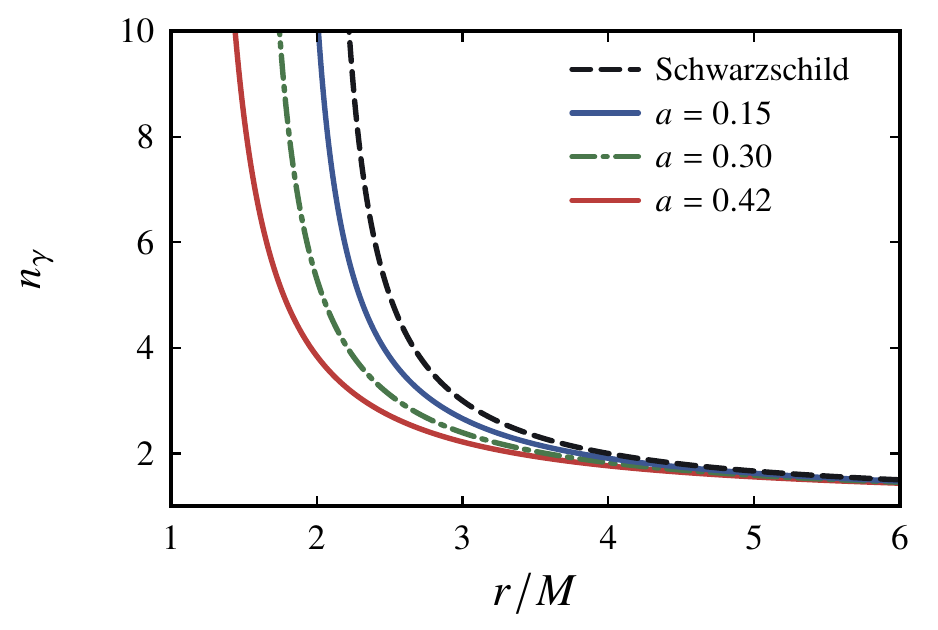}{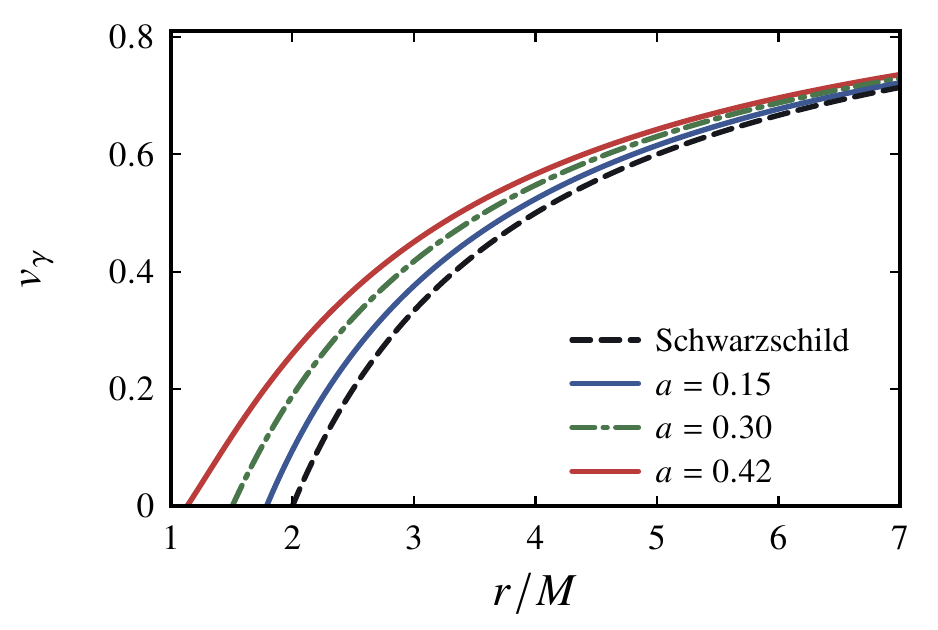}{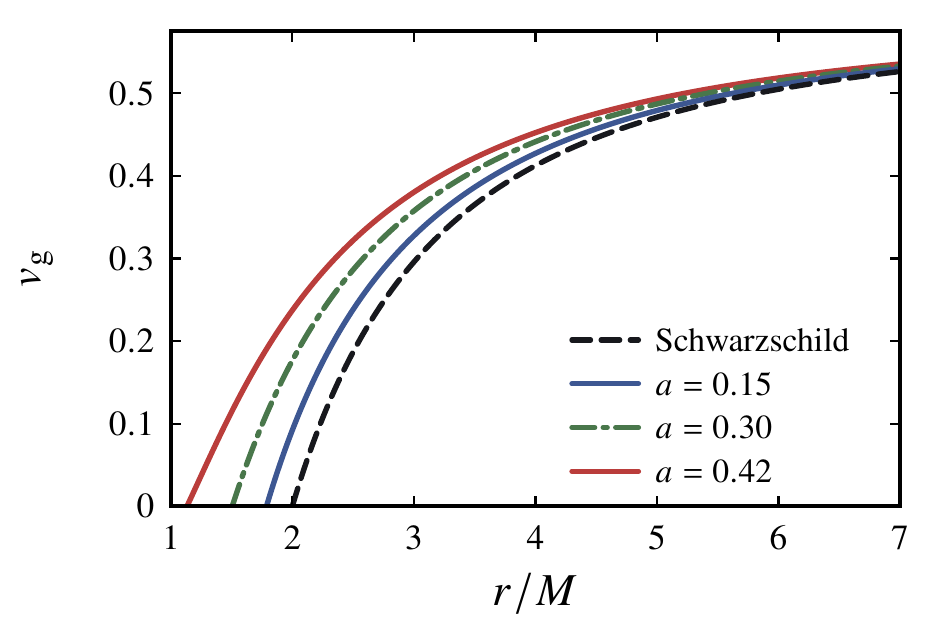}{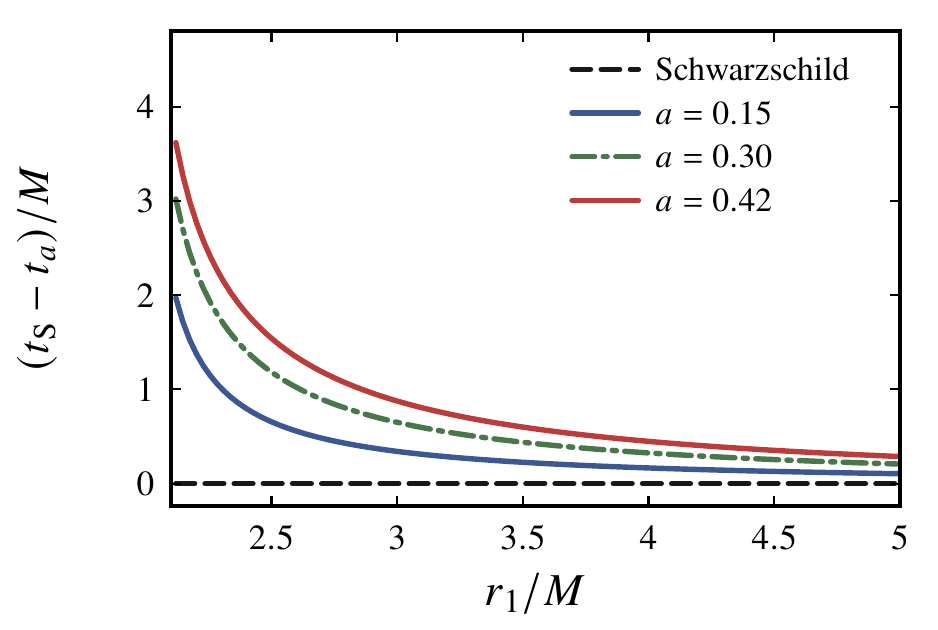}{Radial propagation in the common time coordinate normalized at infinity. (i) Optical index, (ii) photon speed, (iii) group velocity for a rest energy equal to 80 percent of the conserved energy and (iv) advance relative to Schwarzschild for a receiver at twenty gravitational radii.}{fig:optics}

\subsection{Phase, group velocity and time of flight}
For outgoing radial motion, put $\chi=m^2/E^2$. The phase index $p_r/E$ and the coordinate group velocity are~\cite{mdrMatter,mdrBWorm}
\begin{equation}
 n_m=\frac{\sqrt{1-\chi f}}{f},\qquad
 v_{\rm g}=\frac{\partial E}{\partial p_r} =\frac{f^2p_r}{E}=f\sqrt{1-\chi f}.
\end{equation}
For photons $n_\gamma=1/f$ and $v_\gamma=f$. Both photon quantities tend to unity at infinity. In the bumblebee spacetime of Ref.~\cite{mdrBumblebee}, a constant radial rescaling persists in this limit. In the present case $v_\gamma-v_{\gamma,\Sch}= \eta/x^2+O(a^3/x^4)$, while the locally measured photon speed is unity at every exterior point.

For two fixed radii $r_2>r_1>2M$ the travel time is
\begin{equation}
 t_m=\int_{r_1}^{r_2}\frac{\dd r}{f\sqrt{1-\chi f}}.
 \label{eq:flight}
\end{equation}
In particular, $t_{\gamma,\Sch}=r_2-r_1+2M\ln[(r_2-2M)/(r_1-2M)]$. For the leading exterior with $\eta<1$, partial fractions give
\begin{align}
 \frac{t_\gamma^{\rm tail}}{M}
 &=x_2-x_1+\sum_{j=\pm}
 \frac{x_j^2}{x_j-x_{-j}}
 \ln\frac{x_2-x_j}{x_1-x_j},
 \label{eq:tlog}
\end{align}
where $x_i=r_i/M$ and $x_\pm=x_\pm^{\rm tail}$. For the exact lapse, $\partial_{r_2}t_\gamma=1/f(r_2)$, $\partial_{r_1}t_\gamma=-1/f(r_1)$ and
\begin{equation}
 \partial_a(t_\gamma/M)=-\int_{x_1}^{x_2}\frac{F_a}{F^2}\,\dd x<0.
\end{equation}
The first correction at fixed endpoints is
\begin{equation}
 \frac{t_\gamma-t_{\gamma,\Sch}}{M}
 =-\eta\left(\frac{1}{x_1-2}-\frac{1}{x_2-2}\right)+O(a^2).
 \label{eq:advance}
\end{equation}
The signal arrives earlier than in Schwarzschild and later than in flat spacetime. The first inequality follows from $F>F_{\Sch}$ and the second from $F<1$. When both endpoints follow characteristic orbits, their displacement also contributes to the delay~\cite{ncSui}. This accounts for the importance of specifying the endpoints in comparisons with other deformations~\cite{ncDelay,ncNeutrino}.

Table~\ref{tab:geo} and Fig.~\ref{fig:optics} give the numerical results. For a mass scale of $4\times10^6M_\odot$, representative of Sagittarius A$^*$~\cite{thGravity}, $GM/c^3=19.70$ s. Using the radii $9.461\times10^{15}$ m and $9.470\times10^{15}$ m of Ref.~\cite{mdrBumblebee}, the flat travel time is $3.0021\times10^4$ s. The Schwarzschild logarithm adds $37.47$ ms. For the illustrative width $a=0.30$, the Lorentzian correction amounts to $-8.93$ ns.

Table~\ref{tab:geo} shows that both signals arrive earlier as $a$ increases, yet the time between their arrivals grows. To see why, let $s_m=\sqrt{1-\chi f}$ and consider simultaneous emission. Rationalizing the difference of the two integrands gives
\begin{equation}
 t_m-t_\gamma=\int_{r_1}^{r_2}
 \frac{\chi\,\dd r}{s_m(1+s_m)} .
 \label{eq:lag}
\end{equation}
For $0<\chi f<1$, increasing $a$ reduces $s_m$ and increases the integrand. For $m/E=0.8$, the lag grows from $9.0984M$ in Schwarzschild to $9.2153M$ at $a=0.42$. The photon gains more time than the massive particle.

Expanding Eq.~\eqref{eq:lag} for $\chi\ll1$ gives
\begin{equation}
t_m-t_\gamma=\frac{\chi}{2}(r_2-r_1)
+\frac{3\chi^2}{8}\int_{r_1}^{r_2}f\,\dd r+O(\chi^3).
 \label{eq:massdelay}
\end{equation}
At fixed Killing energy the dependence of the coordinate lag on smearing starts at order $a(m/E)^4$. A static receiver at $r_2$ measures $\Delta\tau_2=\sqrt{f(r_2)}(t_m-t_\gamma)$. At finite $r_2$ the clock factor already contributes at order $a(m/E)^2$.

\section{Scalar waves and the capture cross section}
\label{sec:wave}

A minimally coupled scalar field of mass $\mu$ satisfies $(\nabla_\nu\nabla^\nu-\mu^2)\Phi=0$. Upon writing $\Phi=\e^{-\ii\omega t}Y_{\ell m_\varphi}(\theta,\varphi)\psi_\ell(r)/r$ and $\dd r_*/\dd r=1/f$, we obtain
\begin{align}
 \frac{\dd^2\psi_\ell}{\dd r_*^2}
+\left[\omega^2-V_\ell^{\rm KG}(r)\right]\psi_\ell&=0,
 \label{eq:kg}\\
 V_\ell^{\rm KG}(r)&=f\left[\mu^2+\frac{\ell(\ell+1)}{r^2} +\frac{f'}{r}\right].
 \label{eq:barrier}
\end{align}
A prime denotes a derivative with respect to $r$. For the Lorentzian mass distribution, $f'/r=2m_\Theta/r^3-8\pi\rho_\Theta$. Keeping the density term is essential when computing the barrier from the enclosed mass. In Schwarzschild this combination reduces to $2M/r^3$~\cite{thUnruh,thSanchez}. For $\mu=0$ and $\ell=1$, increasing $a$ from zero to $0.42$ shifts the maximum from $2.8860M$ to $1.9474M$ and increases its height from $0.09926/M^2$ to $0.16230/M^2$. This behavior extends the trend of the leading exterior potential~\cite{ncCampos}.

\figfour{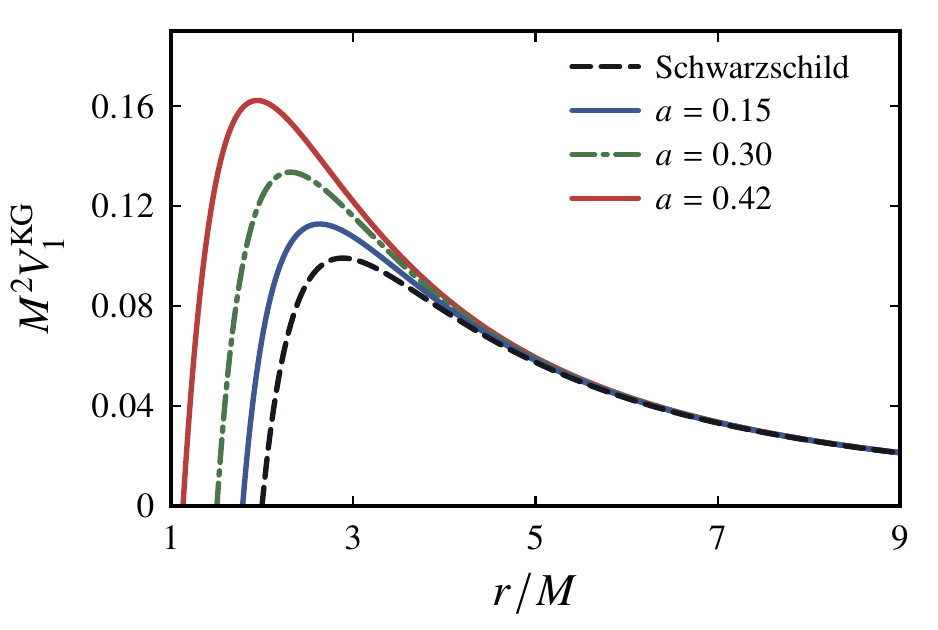}{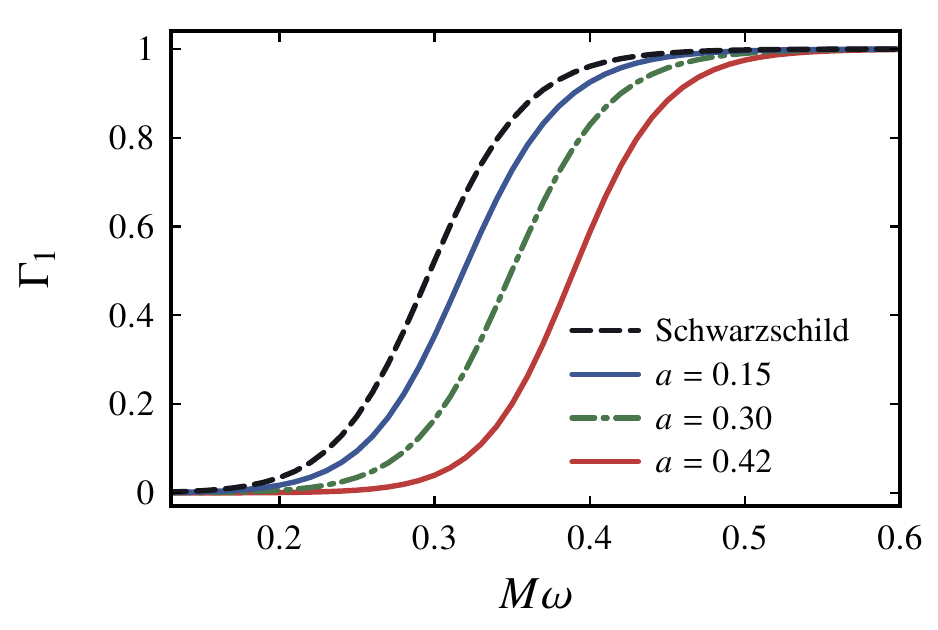}{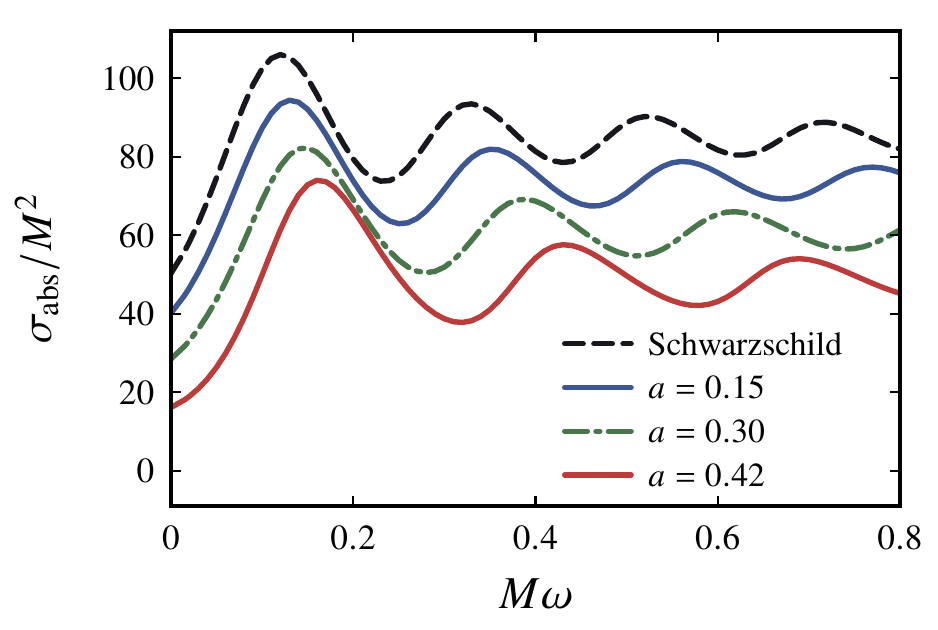}{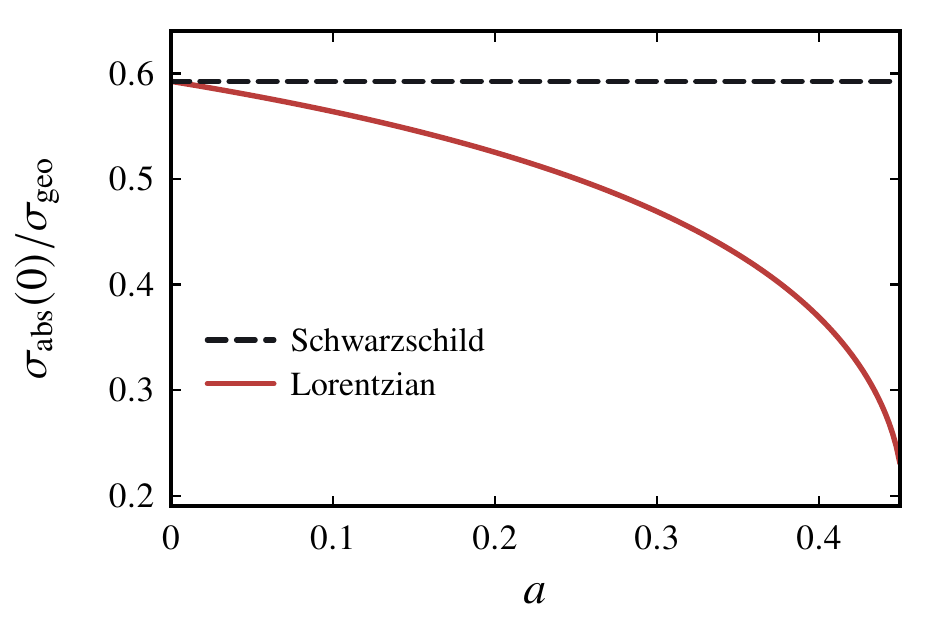}{Massless scalar waves. (i) Dipole potential, (ii) dipole transmission probability, (iii) absorption cross section summed over partial waves and (iv) ratio of the low frequency limit to the geometric capture area. The last panel compares the Lorentzian family with the Schwarzschild value.}{fig:wave}

\subsection{Transmission and absorption}
For a massless field, choose a unit ingoing amplitude at the future horizon. With the time dependence of Eq.~\eqref{eq:kg}, the radial solutions have the limits
\begin{equation}
 \psi_\ell\sim
 \begin{cases}
\e^{-\ii\omega r_*}, &r_*\to-\infty,\\
A_\ell^{\rm in}\e^{-\ii\omega r_*}
+A_\ell^{\rm out}\e^{\ii\omega r_*},&r_*\to+\infty .
 \end{cases}
\end{equation}
Conservation of the Wronskian gives $|A_\ell^{\rm in}|^2-|A_\ell^{\rm out}|^2=1$. The transmitted fraction and total absorption cross section are~\cite{ncAnacleto,ncMonopole,ncWan,ncPaula}
\begin{equation}
 \Gamma_\ell=\frac{1}{|A_\ell^{\rm in}|^2},\qquad
 \sigma_{\absb}(\omega)=\frac{\pi}{\omega^2}
 \sum_{\ell=0}^{\infty}(2\ell+1)\Gamma_\ell .
 \label{eq:sigma}
\end{equation}
The displacement of the dipole barrier is visible in the transmitted flux. At $M\omega=0.30$, $\Gamma_1$ decreases from $0.52264$ to $0.03988$ between the two extreme curves of Fig.~\ref{fig:wave}. At the same frequency the total cross section decreases from $89.67M^2$ to $38.76M^2$. The oscillations in the total cross section reflect the successive contributions of higher partial waves~\cite{thSanchez,thDecanini}.

The two ends of the spectrum can be understood directly from Eq.~\eqref{eq:sigma}. At zero frequency the radial monopole $R_0=\psi_0/r$ satisfies $(r^2fR_0')'=0$. Regularity sets the integration constant $r^2fR_0'$ to zero. With unit horizon amplitude, $R_0\simeq1/r_+$, so in the overlap $M\ll r\ll\omega^{-1}$ we have $\psi_0\simeq r/r_+$. The leading standing wave $\sin(\omega r)/(\omega r_+)$ has precisely this behavior. Its incident amplitude gives~\cite{thUnruh,thDas,rnWave}
\begin{equation}
 |A_0^{\rm in}|\simeq\frac{1}{2\omega r_+}, \qquad \Gamma_0\simeq 4\omega^2 r_+^2 .
 \label{eq:smon}
\end{equation}
Only the monopole contributes to the limit. At high frequencies a partial wave has impact parameter $(\ell+1/2)/\omega$. Approximating $\Gamma_\ell$ by unity below $b_c$ and zero above it gives $\sum_{\ell=0}^{L}(2\ell+1)=(L+1)^2$ with $L+1\simeq\omega b_c$. We in this sense, recover~\cite{thDecanini,ncPaula}
\begin{align}
 \lim_{\omega\to0}\sigma_{\absb}(\omega)&=A_+=4\pi M^2h^2,\\
 \lim_{\omega\to\infty}\sigma_{\absb}(\omega)&=\sigma_{\geo}=\pi b_c^2 .
\end{align}
The first limit agrees with the suppression found in Ref.~\cite{ncAnacleto}. The second is particularly useful because the same $b_c$ fixes the shadow radius seen from infinity. Table~\ref{tab:wave} compares both limits with finite frequency results. Appendix~\ref{app:num} gives the numerical procedure.

\begin{table}[t]
\centering
\caption{Massless scalar absorption in units of $M^2$. The two middle frequency columns refer to the full wave equation. The final column is independent of the overall length scale.}
\label{tab:wave}
\begin{ruledtabular}
\begin{tabular}{cccccc}
$a$ & $A_+$ & $M\omega=0.2$ & $M\omega=0.8$ & $\sigma_{\geo}$ & $A_+/\sigma_{\geo}$\\
\hline
0 & 50.265 & 79.495 & 81.997 & 84.823 & 0.59259\\
0.15 & 40.142 & 73.917 & 75.958 & 73.499 & 0.54615\\
0.3 & 28.484 & 69.142 & 61.378 & 60.702 & 0.46924\\
0.42 & 16.135 & 66.490 & 45.226 & 48.310 & 0.33399\\
\end{tabular}
\end{ruledtabular}
\end{table}

\subsection{A mass independent measure of smearing}

The area ratio $\mathcal R=4h^2M^2/b_c^2$ decreases strictly with $a$. For $0<a<a_{\rm e}$ the mass fraction $u$ depends only on $x/a$. In this regard, $a u_a=-xu_x$ and
\begin{equation}
D(x,a)=\frac{F_a}{xF_x}
=\frac{xu_x}{a(u-xu_x)} .
 \label{eq:D}
\end{equation}
Differentiating the horizon condition yields $\dd\ln h/\dd a=-D(h,a)$. At the photon sphere the derivative of $x^2/F$ with respect to $x$ vanishes. In this sense, the implicit variation of $c_{\ph}$ drops out of the derivative of $b_c$, and $\dd\ln(b_c/M)/\dd a=-D(c_{\ph},a)$.

For $x\geq h$, the product $xu_x=4ax^3/[\pi(x^2+a^2)^2]$ decreases, since $h/a>y_{\rm e}>\sqrt{3}$. Moreover, $u-xu_x$ is positive at $h$ and increases outwards. Therefore,
\begin{equation}
\frac{\dd\ln\mathcal R}{\dd a}
=2\big[D(c_{\ph},a)-D(h,a)\big]<0 .
 \label{eq:monotone}
\end{equation}
The horizon contracts more rapidly, in fractional terms, than the shadow. One may therefore infer $a$ from the ratio alone. Near Schwarzschild, inversion gives
\begin{equation}
 a=\frac{3\pi}{4}\left(1-\frac{27}{16}\mathcal R\right)
 +O\left[\left(1-\frac{27}{16}\mathcal R\right)^2\right].
\end{equation}
Once $a$ is known, $b_c/M$ fixes $M$ for a given physical capture radius. An angular shadow measurement also needs the distance to the source.

\subsection{Black holes with equal masses and shadows}

We now compare the full solution with $F_{\RN}=1-2/x+q_{\rm e}^2/x^2$, where $q_{\rm e}=|Q|/M\leq1$. All probes in this comparison are neutral. Write $B=b_c/M$ and $s_Q=q_{\rm e}^2$. For the charged solution~\cite{rnWave},
\begin{align}
 c_{\RN}&=\frac{3+\sqrt{9-8s_Q}}{2},\qquad
 h_{\RN}=1+\sqrt{1-s_Q}, \notag\\
 B^2&=\frac{2c_{\RN}^3}{c_{\RN}-1}.
 \label{eq:rnmatch}
\end{align}
The expression for $B^2$ increases strictly with $c_{\RN}$ on $[2,3]$. Therefore, each $4\leq B\leq3\sqrt3$ determines a unique charge magnitude. For the Lorentzian geometry we define
\begin{equation}
 \mathcal Q(x,a)=x^2(F-F_{\Sch})=2x(1-u).
\end{equation}
Suppressing $a$ in the argument, we have $\mathcal Q(\infty)=\eta$. At finite $x$, its value depends on the mass outside that sphere. In fact,
\begin{equation}
 1-u(x)=\int_x^\infty u_s(s,a)\,\dd s>xu_x(x,a)
 \qquad(a>0),
\end{equation}
because $s^2u_s=4as^4/[\pi(s^2+a^2)^2]$ increases strictly. It follows that $\mathcal Q'(x)>0$, where the prime denotes differentiation with respect to $x$.

For equal shadows the maxima of $F/x^2$ and $F_{\RN}/x^2$ have the same value $B^{-2}$. Consider $a>0$. Since $c_{\RN}\geq2>h$, evaluating the first function at $c_{\RN}$ yields $\mathcal Q(c_{\RN})\leq s_Q$. Moreover,
\begin{equation}
 \left.\frac{\dd}{\dd x}\frac{F}{x^2}\right|_{c_{\RN}}
 =\frac{\mathcal Q'(c_{\RN})}{c_{\RN}^4}
 +\frac{4[s_Q-\mathcal Q(c_{\RN})]}{c_{\RN}^5}>0.
\end{equation}
The maximum of the Lorentzian potential therefore lies at $c_{\ph}>c_{\RN}$. Comparing the two potentials at this second maximum yields
\begin{equation}
 \mathcal Q(c_{\RN})<s_Q<\mathcal Q(c_{\ph})<\eta .
 \label{eq:bounds}
\end{equation}
The two lapse functions cross once, between the photon spheres. Since $h_{\RN}<c_{\RN}$ and $\mathcal Q$ increases, we obtain
\begin{equation}
 \mathcal Q(h_{\RN})<q_{\rm e}^2,\qquad F(h_{\RN},a)<0.
\end{equation}
In this sense, $h>h_{\RN}$. At equal mass and shadow size, the Lorentzian black hole has a larger absorption cross section in the zero frequency limit. Expanding the matching condition around Schwarzschild gives
\begin{align}
 q_{\rm e}^2&=\eta-\frac{16a^3}{27\pi}+O(a^4),\\
 \frac{\sigma_{\absb}(0)}{\sigma_{\absb}^{\RN}(0)}
 &=1+\frac{10a^3}{27\pi}+O(a^4).
 \label{eq:shadowratio}
\end{align}
Indeed, the first difference in the two lapse functions enters at order $a^3$. Stationarity allows the matching at this order to be performed at $x=3$, and the resulting horizon shift to be evaluated at $x=2$.

At $a=0.30$ the excess is $1.54\%$. At $a=0.40$, the common impact parameter is $4.01387M$ and $q_{\rm e}^2=0.993003$. The respective horizon radii are $1.21925M$ and $1.08365M$, giving an excess of $26.59\%$. At $a_*=0.40310806$ the common shadow reaches $B=4$, the smallest allowed for a charged black hole. Larger widths yield $B<4$.

The steep increase in Fig.~\ref{fig:match}(iv) follows from $h_{\RN}=1+\sqrt{1-s_Q}$. As $a\to a_*^-$, the Lorentzian horizon remains simple, while the two charged horizons approach each other. Writing $h_*=h(a_*)$, we find
\begin{equation}
 \frac{A_+}{A_+^{\RN}}=h_*^2\left[1-2\sqrt{s'_*(a_*-a)}  +O(a_*-a)\right],
 \label{eq:edge}
\end{equation}
where $s'_*=s_Q'(a_*)=2.24555$ and $h_*=1.20709$. The excess increases strictly to $45.71\%$ (Appendix~\ref{app:mono}). In this statement we take $\omega\to0$ at each fixed subextremal geometry before approaching $a_*$.

\figfour{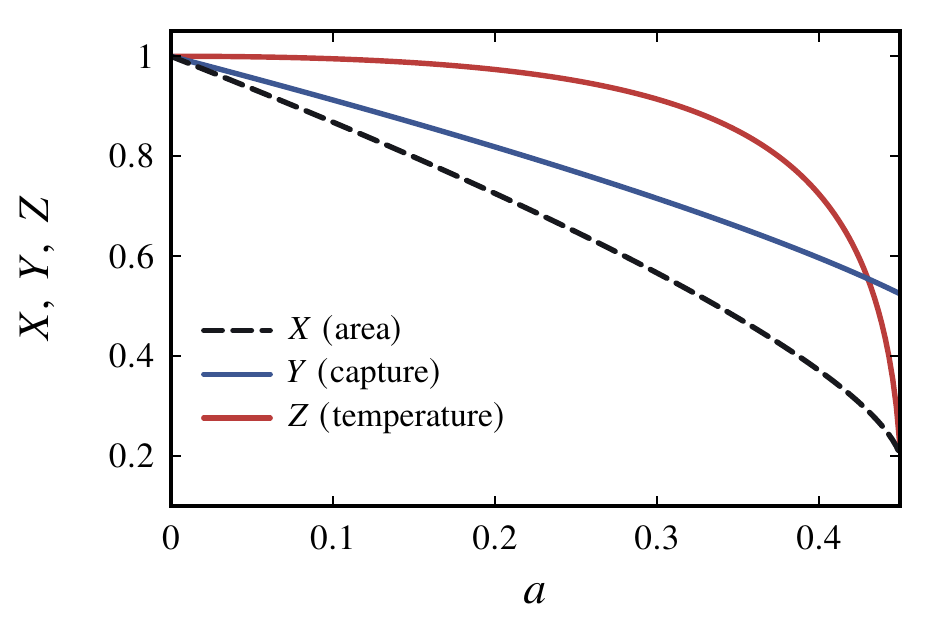}{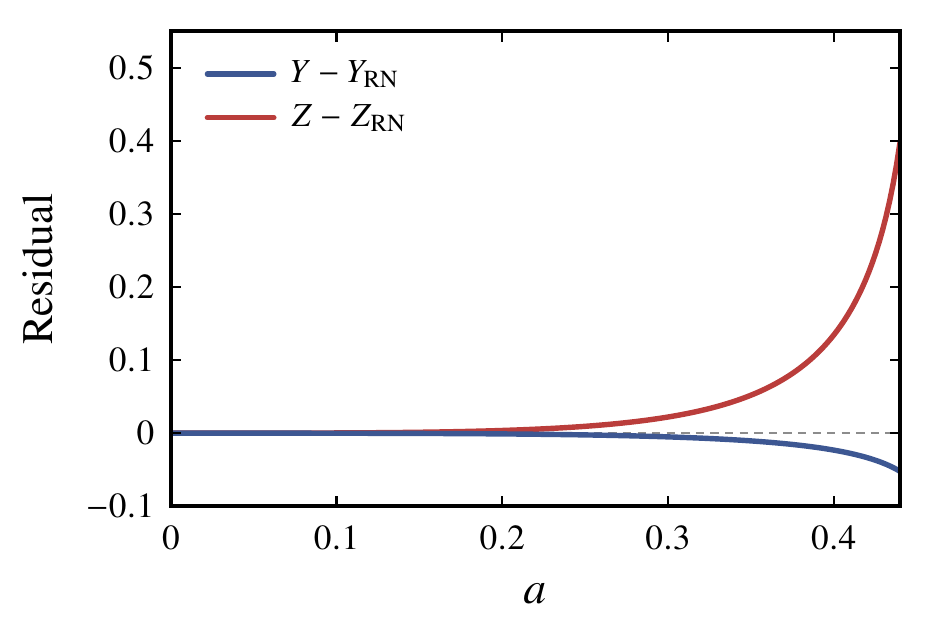}{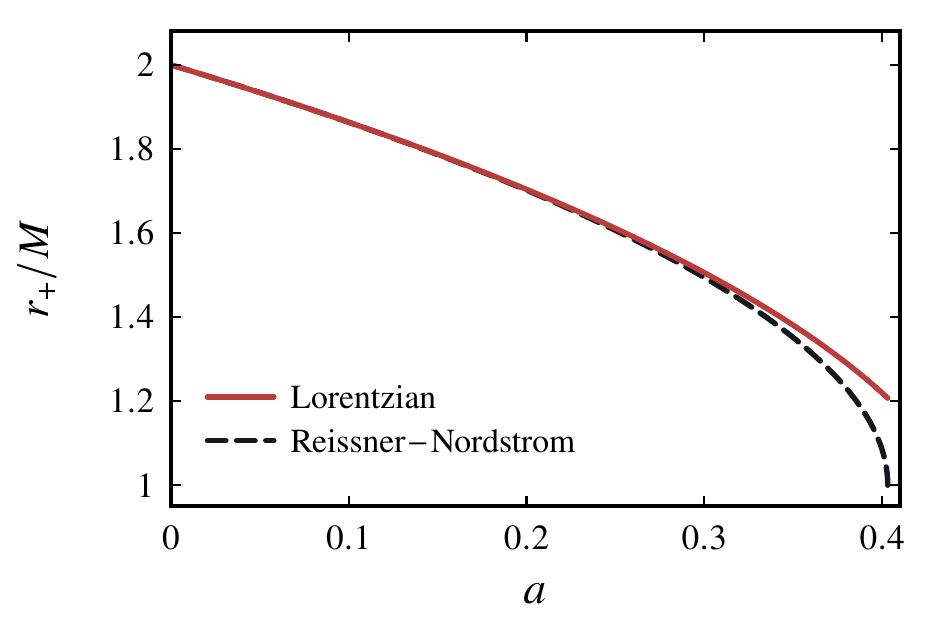}{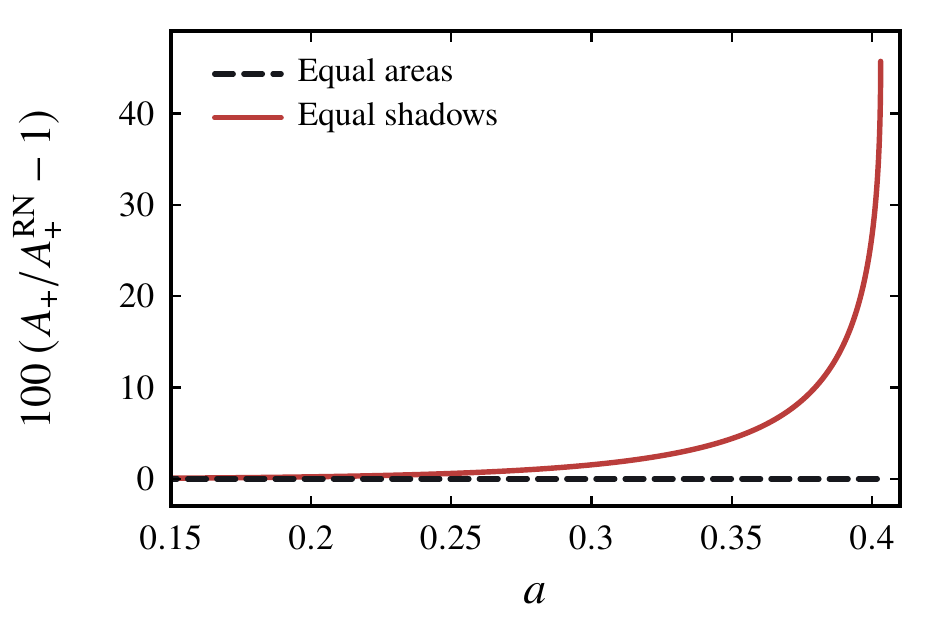}{(i) Horizon area, capture area and Hawking temperature relative to Schwarzschild. (ii) Differences in capture area and temperature at equal mass and horizon area. (iii) Horizon radii at equal mass and shadow size. (iv) Percentage excess in the Lorentzian absorption cross section at low frequencies for the same shadow.}{fig:match}

\textit{Equal horizon areas.} The converse comparison fixes $M$ and $A_+$. It is useful to introduce the Schwarzschild normalized quantities
\begin{equation}
 X=\frac{h^2}{4},\qquad Y=\frac{b_c^2}{27M^2},\qquad
 Z=8\pi MT_H=2F_x(h,a),
\end{equation}
where $T_H=f'(r_+)/(4\pi)$~\cite{thHawking,ncParticles}. The expansion of Eq.~\eqref{eq:tail} gives
\begin{align}
 X&=1-\frac{\eta}{2}-\frac{\eta^2}{16}+O(a^3),\\
 Y&=1-\frac{\eta}{3}-\frac{\eta^2}{27}+O(a^3),\\
 Z&=1-\frac{\eta^2}{16}+O(a^3).
\end{align}
The linear temperature correction cancels~\cite{ncHBAR}. At a prescribed horizon $1\leq h<2$, the charged solution has $q_{\rm e}^2=h(2-h)=\mathcal Q(h)$. It follows that $F>F_{\RN}$ everywhere outside the common horizon. Maximizing $F/x^2$ gives $Y<Y_{\RN}$, whereas $Z-Z_{\RN}=2\mathcal Q'(h)/h^2>0$. At small widths these residuals are
\begin{align}
 Y-Y_{\RN}&=-\frac{5}{162}\eta a^2+O(a^4),\\
 Z-Z_{\RN}&=\frac{1}{12}\eta a^2+O(a^4).
\end{align}
As shown in Fig.~\ref{fig:match}, at equal shadows the horizons differ. At equal horizon areas the capture area decreases and the temperature increases relative to the charged solution.

\subsection{How does the absorption difference change with frequency?}

We consider the pair with $a=0.40$ and $s_Q=0.993003$. Figure~\ref{fig:matchedWaves}(i) shows that the two spectra oscillate about the same capture area, $\pi b_c^2\simeq50.615M^2$, compared with $27\pi M^2\simeq84.823M^2$ for Schwarzschild. The common orbital frequency $\Omega_{\ph}=1/b_c$ accounts for the similar spacing of the oscillations~\cite{thDecanini,macedoMatched}. To resolve the difference, we subtract the partial cross sections at each frequency,
\begin{equation}
 \delta\sigma_\ell=\frac{\pi(2\ell+1)}{\omega^2}
 \left(\Gamma_\ell-\Gamma_\ell^{\RN}\right),\qquad
\delta\sigma=\sum_{\ell=0}^\infty\delta\sigma_\ell .
 \label{eq:partialdiff}
\end{equation}
The Lorentzian excess falls from $26.59\%$ at zero frequency to $11.42\%$ at $M\omega=0.05$. The first crossing occurs at $M\omega\simeq0.08476$. At $M\omega=0.10$ the Lorentzian cross section is already $2.89\%$ smaller.

\figtwo{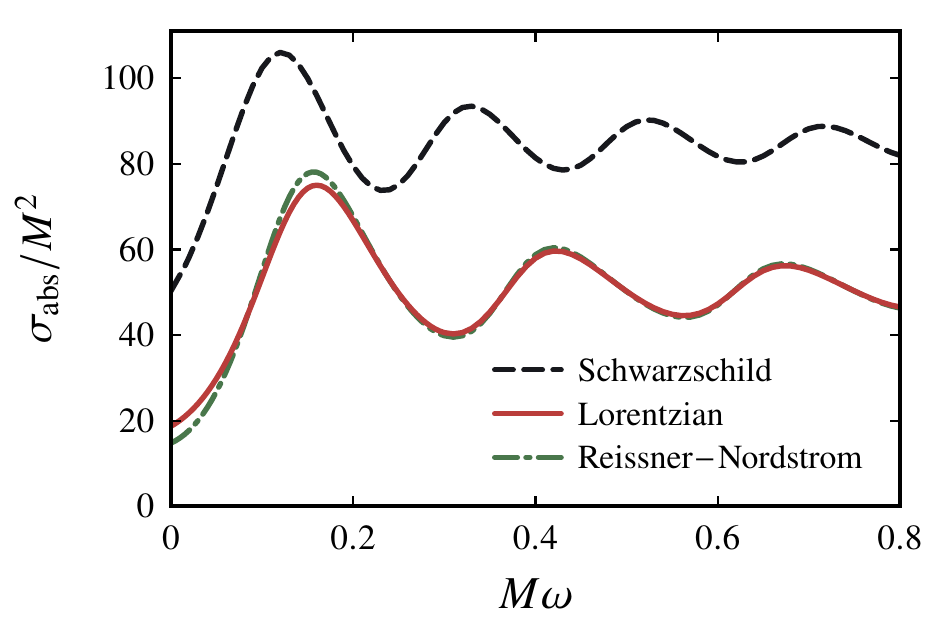}{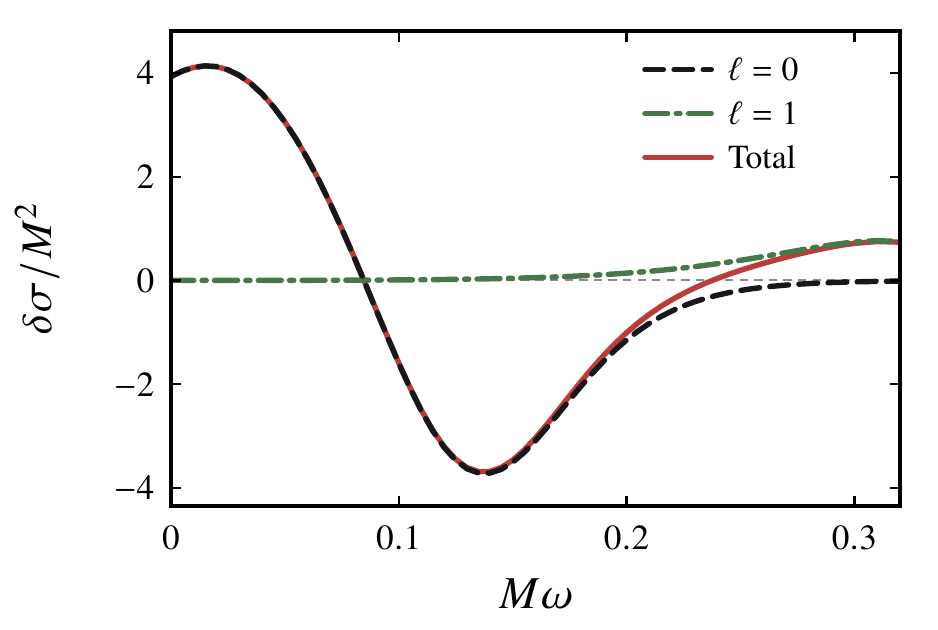}{(i) Scalar absorption for the two black holes with equal masses and shadows, together with Schwarzschild at the same mass. (ii) Lorentzian minus charged cross section, with the monopole and dipole contributions shown separately. The horizontal line marks equality.}{fig:matchedWaves}

Figure~\ref{fig:matchedWaves}(ii) identifies the origin of the two crossings. At $M\omega=0.10$, the monopole contributes $-1.596M^2$ and the dipole contributes $0.010M^2$. As the monopole transmission approaches unity in both geometries, its contribution to the difference decreases in magnitude. The dipole then compensates for the monopole at $M\omega\simeq0.23762$. At $M\omega=0.30$ the two contributions are $-0.028M^2$ and $0.741M^2$, respectively. In this sense, the horizon areas fix the ordering at long wavelengths, while the relative transmission of successive multipoles determines the ordering at finite frequencies.

\section{Interparticle potential and electron scattering}
\label{sec:born}

The barrier in Eq.~\eqref{eq:barrier} governs waves incident on the black hole. A second scattering problem arises when the radial dispersion relation is used to model an interaction between particles~\cite{mdrKR,mdrBumblebee,mdrScattering}. We specify the interaction explicitly, since the radial Hamiltonian alone fixes neither the coupling of the particles nor the spatial Green function.

\subsection{Static interaction}

At a given radius $R$, let $f_R=f(R)$. Following the isotropic extension of the radial momentum prescription of Ref.~\cite{mdrBumblebee}, take the static kernel
\begin{equation}
 G_R(\bm p)=\frac{1}{f_R^2\bm p^2+\mu^2 f_R} .
\end{equation}
Throughout this section $\mu$ is the mediator mass and $g$ is the dimensionless product of the source couplings. The Fourier transform is taken at fixed $R$ with separation $s=|\bm s|$. Angular integration gives
\begin{align}
 V(s;R)&=g\int\frac{\dd^3p}{(2\pi)^3}
\e^{\ii\bm p\cdot\bm s}G_R(\bm p)\notag\\
 &=\frac{g}{2\pi^2s f_R^2}
 \int_0^\infty\frac{p\sin(ps)}{p^2+\mu^2/f_R}\,\dd p\notag\\
 &=\frac{g}{4\pi s f_R^2}\exp\left(-\frac{\mu s}{\sqrt{f_R}}\right).
 \label{eq:frozen}
\end{align}
For example, the last step follows by differentiating the cosine transform of $(p^2+\mu^2/f_R)^{-1}$. The prescription retains the radial coefficient of Eq.~\eqref{eq:mdr} in all three directions. The full canonical symbol instead has the two transverse coefficients $f_R$. Its transform involves the ellipsoidal distance $\sqrt{s_r^2/f_R^2+s_\perp^2/f_R}$ and the Jacobian $f_R^{-2}$. For radial separation this second transform gives
\begin{equation}
 V_{\rm can}(s;R)=\frac{g\,\e^{-\mu s/\sqrt{f_R}}}{4\pi s f_R} =f_R V(s;R).
\end{equation}
In this sense, even for a radial separation the transverse momenta affect the normalization. We retain Eq.~\eqref{eq:frozen} for the comparison with the isotropic prescription.

To compare with the radial potential used in Refs.~\cite{mdrKR,mdrBumblebee}, we set $s=R=r$ after the transform and define the central interaction to vanish for $r\leq r_+$. In the exterior it reads
\begin{equation}
 V_\mu(r)=\frac{g\,\e^{-\mu r/\sqrt f}}{4\pi r f^2},
 \qquad V_0(r)=\frac{g}{4\pi r f^2}.
 \label{eq:yuk}
\end{equation}
The identification of separation with areal radius defines a model for the interaction. We use it in the flat space Born integral with plane wave states. The curved spacetime absorption calculation in Sec.~\ref{sec:wave} uses the wave equation directly.

\figtwo{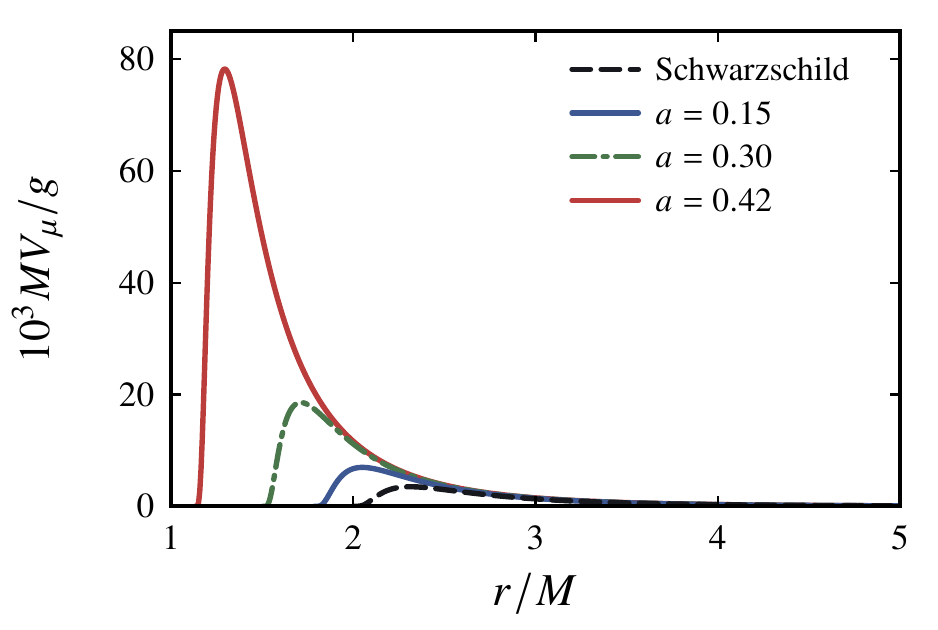}{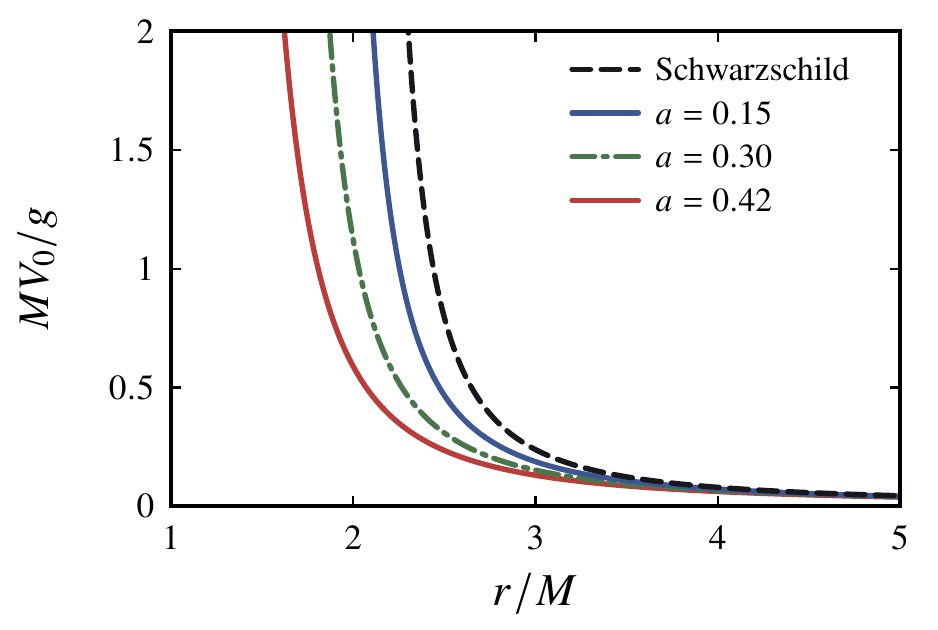}{Radial interaction for (i) a massive mediator with Compton wavelength equal to the gravitational radius and (ii) a massless mediator. Each curve begins outside the corresponding horizon.}{fig:pot}

For a simple horizon $f\simeq f'(r_+)(r-r_+)$. The exponential drives $V_\mu$ to zero there for every $\mu>0$, whereas $V_0$ grows as $(r-r_+)^{-2}$. Far from the hole $V_0\sim g/(4\pi r)$ and $V_\mu\sim g\e^{-\mu M}\e^{-\mu r}/(4\pi r)$. For the latter potential the sensitivity at fixed $r$ is
\begin{equation}
 \frac{\partial \ln |V_\mu|}{\partial a}
 =\frac{F_a}{2F}\left(\frac{\mu r}{\sqrt F}-4\right).
 \label{eq:competition}
\end{equation}
In the massless case smearing reduces the potential at every common radius. A massive mediator introduces a second effect through the screening length. For $\mu M=1$, the peak of $MV_\mu/g$ moves from $x=2.31358$ in Schwarzschild to $x=1.29562$ at $a=0.42$. Its height increases from $0.003493$ to $0.07825$ (Fig.~\ref{fig:pot}).

The radius that controls the change of sign in Eq.~\eqref{eq:competition} has a simple optical interpretation. The minimum of $r/\sqrt f$ occurs at the photon sphere and equals $b_c$. In this regard, $\mu b_c>4$ ensures an increase of $|V_\mu|$ with $a$ throughout the exterior. For $\mu M=1$ the equality occurs at the same $a_*$ as in Eq.~\eqref{eq:edge}. At $a=0.42$ the derivative is negative in the interval $1.7174<r/M<2.2678$, which contains the photon sphere. The peak lies closer to the horizon and continues to grow.

\subsection{Differential and total cross sections}

Consider a nonrelativistic electron of mass $m_e$ and wave number $k$ incident on a heavy source. For the spin independent interaction in Eq.~\eqref{eq:yuk}, the first Born amplitude at momentum transfer $q=2k\sin(\vartheta/2)$ is~\cite{thBorn,thJost,mdrScattering}
\begin{align}
 \mathcal A_{\rm B}(q)&=-2m_e\int_{r_+}^{\infty}
r^2 V_\mu(r)\frac{\sin(qr)}{qr}\,\dd r \notag\\ &=-\frac{g m_e}{2\pi}\int_{r_+}^\infty
 \frac{r\,\e^{-\mu r/\sqrt f}}{f^2}\,\mathrm{sinc}(qr)\,\dd r,
 \label{eq:A}
\end{align}
where $\mathrm{sinc}(z)=\sin z/z$ and $\mathrm{sinc}(0)=1$. The forward limit is regular for $\mu>0$. Since $q\,\dd q=k^2\sin\vartheta\,\dd\vartheta$, the angular integral can be written as
\begin{align}
 \frac{\dd\sigma_{\rm B}}{\dd\Omega}&=|\mathcal A_{\rm B}(q)|^2,\\ \sigma_{\rm B}(k)&=\frac{2\pi}{k^2}\int_0^{2k} q\,|\mathcal A_{\rm B}(q)|^2\,\dd q .
 \label{eq:total}
\end{align}
In flat space the interaction extends down to the origin. With $L=g m_e/(2\pi\mu^2)$, one obtains
\begin{equation}
 \mathcal A_{\rm flat}=-\frac{L}{1+q^2/\mu^2},\qquad
 \sigma_{\rm flat}=\frac{4\pi L^2}{1+4k^2/\mu^2}.
\end{equation}
For a finite black hole mass the Schwarzschild value follows from $f=f_{\Sch}$ and $r_+=2M$ in Eq.~\eqref{eq:A}. For $\mu=0$ the model has both a singular inner endpoint and a Coulomb tail. We use the screened interaction for all integrated cross sections.

\figfour{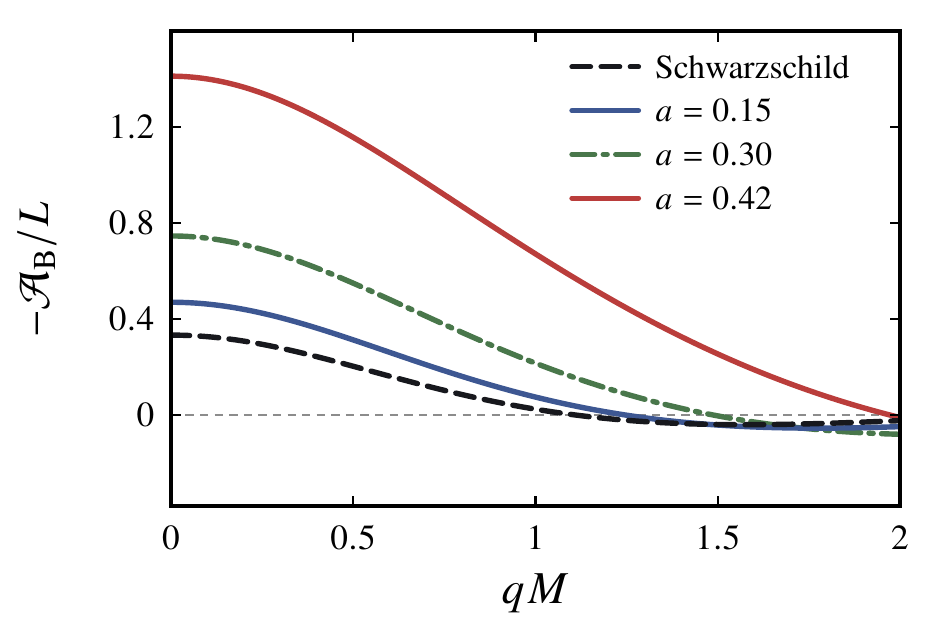}{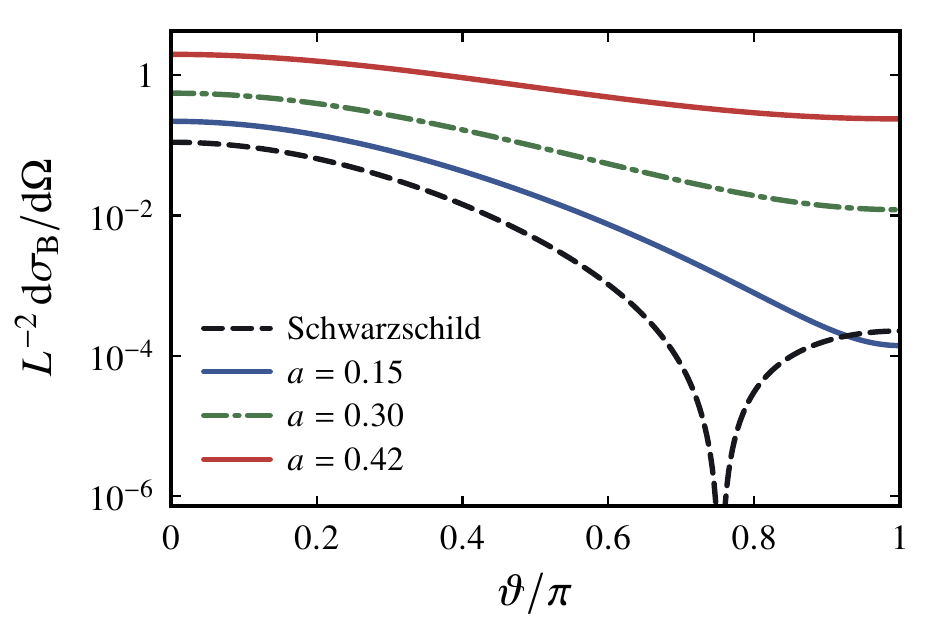}{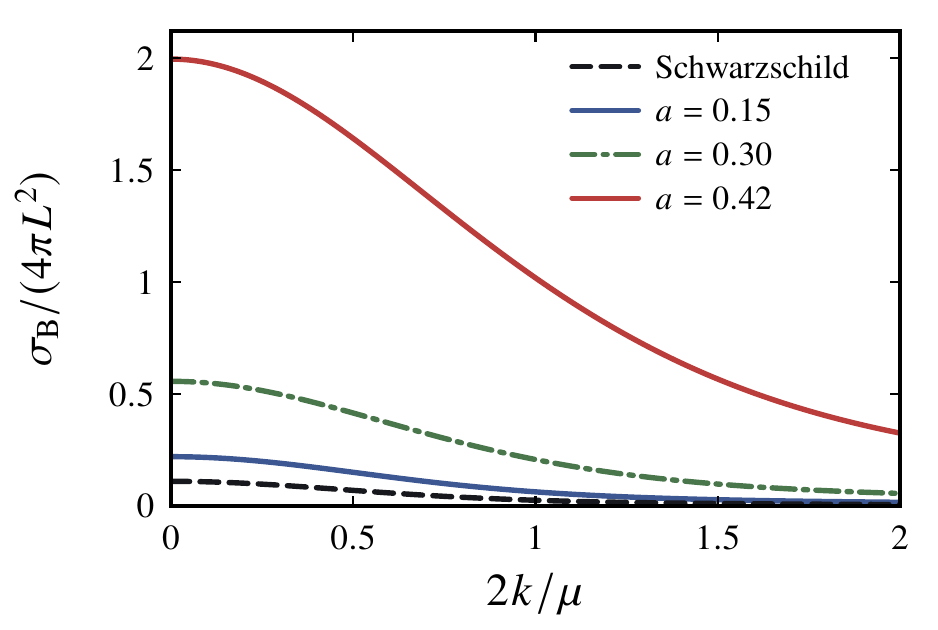}{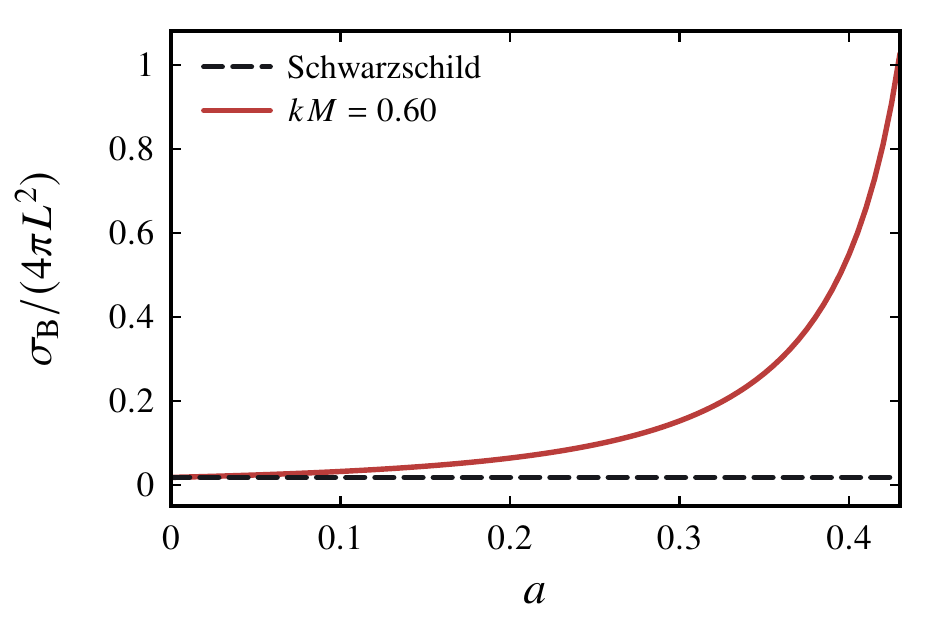}{Born scattering for the massive mediator of Fig.~\ref{fig:pot}. (i) Signed form factor, (ii) angular distribution on a logarithmic scale, (iii) momentum dependence of the integrated cross section and (iv) dependence on the width.}{fig:born}

An analytical expansion follows directly from the finite moments $I_j=\int_{r_+}^{\infty}r^{j+1}f^{-2}\e^{-\mu r/\sqrt f}\,\dd r$. For $q\to0$, the integral in Eq.~\eqref{eq:A} is $I_0-q^2I_2/6+O(q^4)$. Therefore,
\begin{equation}
 \frac{\sigma_{\rm B}}{4\pi L^2}=\mu^4 I_0^2 \left[1-\frac{2k^2I_2}{3I_0}+O(k^4)\right] .
 \label{eq:bornlow}
\end{equation}
The initial decrease with kinetic energy follows from positivity of $I_2/I_0$. A complementary weak field expansion, derived in Appendix~\ref{app:tail}, isolates the first smearing term in the outer part of the amplitude.

Figure~\ref{fig:born} uses $\mu M=1$ throughout and $kM=0.60$ for the angular and width scans. The first zero of the form factor moves from $qM=1.1113$ in Schwarzschild to $1.2480$, $1.4886$ and $1.9731$ at $a=0.15$, $0.30$ and $0.42$, respectively. The largest accessible transfer is $2kM=1.20$. In this regard, the angular distribution has a zero at $\vartheta\simeq135.7^\circ$ in Schwarzschild, while the other three profiles remain finite and positive over the entire angular range.

At this wave number, $\sigma_{\rm B}/(4\pi L^2)$ takes the values $0.01858$, $0.04523$, $0.15289$ and $0.81026$ in order of increasing $a$. A choice $m_eM=10$, $g=0.01$ keeps $k/m_e\leq0.1$ over the energy scan. The sufficient smallness parameter $2m_e\int r|V_\mu|\,\dd r$~\cite{thJost} stays below $0.013$ for the four profiles. The enhancement of the Born cross section and the reduction of the low frequency absorption area have different origins. The former weighs the screened potential outside the horizon. The latter measures the flux transmitted through it.

\section{Radiation in thermal equilibrium}
\label{sec:thermal}
\subsection{Counting states and the Planck spectrum}

We consider $g_*$ massless bosonic degrees of freedom with vanishing chemical potential in a static shell. The temperature at infinity is $T_\infty$. The corresponding proper temperature obeys the Tolman relation $T_{\loc}=T_\infty/\sqrt f$~\cite{thTolman}. We keep the geometry fixed and evaluate the leading phase space contribution to the gas. A flux emitted by the hole also involves the transmission probabilities in Eq.~\eqref{eq:sigma}~\cite{thHawking,ncParticles}.

The full dispersion relation fixes the volume of the momentum ellipsoid at each $r$. Introduce $\dd V_c=r^2\dd r\,\dd\Omega$ and $\dd V_{\rm prop}=\dd V_c/\sqrt f$. The components of the canonical momentum referred to the coordinate lengths are $p_r$, $p_\theta/r$ and $p_\varphi/(r\sin\theta)$. The states with energies below $E$ fill an ellipsoid. Its volume in momentum space is
\begin{equation}
 \mathcal V_p(E,r)=\frac{4\pi}{3}\frac{E}{f} \left(\frac{E}{\sqrt f}\right)^2 =\frac{4\pi E^3}{3f^2}.
\end{equation}
Each state occupies a phase space volume $(2\pi)^3$. Multiplication by $g_*/(2\pi)^3$ and differentiation with respect to $E$ give
\begin{align}
 \frac{\dd N(<E)}{\dd V_c}&=\frac{g_* E^3}{6\pi^2 f^2},\\
 \mathcal G(E,r)&=\frac{\dd^2N}{\dd V_c\,\dd E} =\frac{g_* E^2}{2\pi^2 f^2}.
 \label{eq:states}
\end{align}
Equivalently, the proper volume measure with the local momentum gives $g_*\epsilon^2\dd\epsilon/(2\pi^2)$ per unit proper volume~\cite{thOptical,thBrick}. For the isotropic radial prescription of Ref.~\cite{mdrBumblebee}, all semiaxes are $E/f$ in the present metric. Its density is $\mathcal G_{\rm rad}=g_* E^2/(2\pi^2 f^3)$. Equation~\eqref{eq:states} retains the transverse momenta of the spherical geometry.

The number spectrum is $\mathcal G/(\e^{E/T_\infty}-1)$ and the Killing energy spectrum $u_E$ is $E$ times this expression. For $z=E/T_\infty$ we obtain
\begin{equation}
 \mathcal U(E)\equiv\frac{2\pi^2u_E}{g_*T_\infty^3} =\frac{z^3}{f^2(\e^z-1)}.
 \label{eq:planck}
\end{equation}
The peak stays at $z=2.821439$, the positive solution of $3(1-\e^{-z})=z$. In this sense, changing $a$ modifies the normalization at fixed $r$. A detector measuring proper energy instead finds the peak at $2.821439\,T_{\loc}$.

\subsection{Pressure, internal energy, entropy and heat capacity}

Using the normalization of Eq.~\eqref{eq:states}, the logarithm of the partition function in a shell is~\cite{mdrElectro,mdrPetrov,mdrWorm,mdrKR}
\begin{align}
 \ln\mathcal Z&=-\int\dd V_c\int_0^\infty
 \mathcal G(E,r)\ln(1-\e^{-E/T_\infty})\,\dd E\notag\\
 &=C_*T_\infty^3 V_{\rm opt},\qquad
 C_*=\frac{\pi^2g_*}{90},\qquad
 V_{\rm opt}=\int\frac{\dd V_c}{f^2}.
 \label{eq:partition}
\end{align}
We used $\int_0^\infty z^2\ln(1-\e^{-z})\,\dd z=-\pi^4/45$. From $\mathcal F_\infty=-T_\infty\ln\mathcal Z$ one obtains $U_\infty=3C_*T_\infty^4 V_{\rm opt}$, $S=4C_*T_\infty^3 V_{\rm opt}$ and $C_V=3S$. In the isotropic radial model, replacing $V_{\rm opt}$ by $\int \dd V_c/f^3$ gives the four corresponding coordinate quantities. For a static observer the pressure, proper energy density, entropy density and heat capacity per unit proper volume are
\begin{align}
 P&=C_*T_\infty^4 f^{-2}, & u_{\loc}&=3P,\label{eq:pressure}\\
 s&=4C_*T_\infty^3 f^{-3/2}, & c_V&=3s.
 \label{eq:entropy}
\end{align}
Indeed, $U_\infty=\int\sqrt f\,u_{\loc}\dd V_{\rm prop}$ and $S=\int s\,\dd V_{\rm prop}$. The factor $\sqrt f$ converts the proper energy into Killing energy.

\figtwo{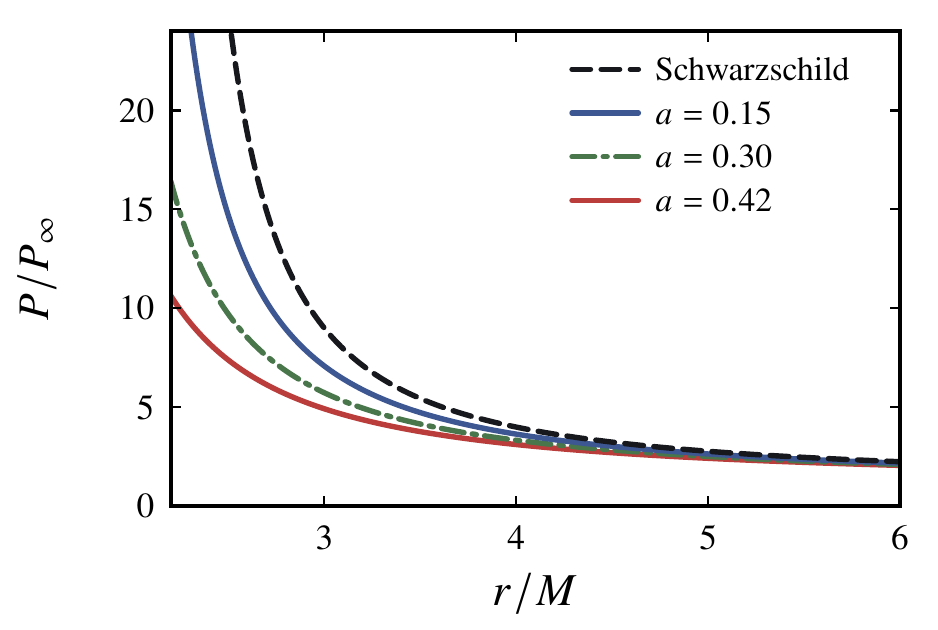}{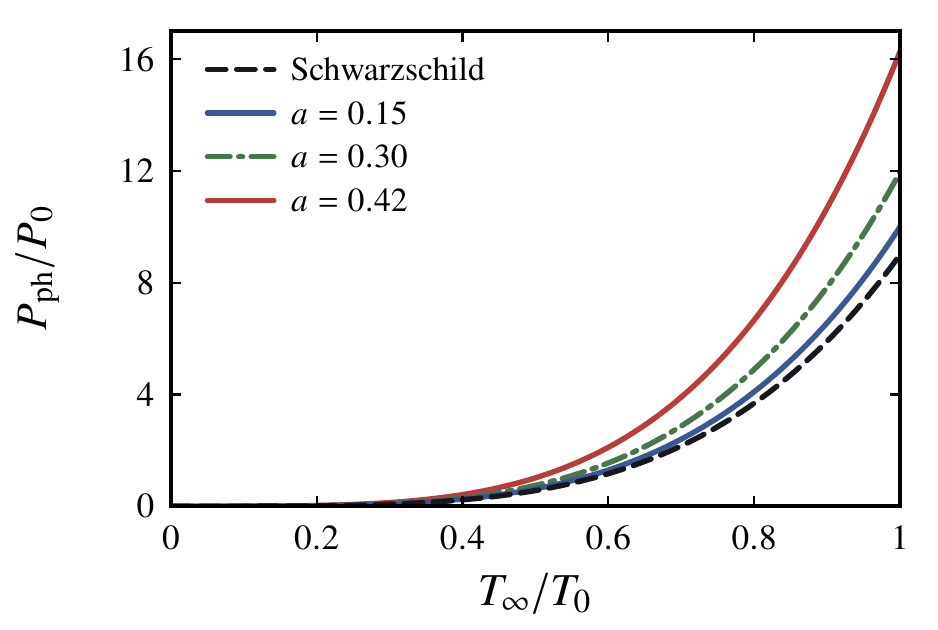}{Pressure of the massless gas. (i) Radial profile in units of the pressure at infinity. (ii) Temperature dependence at each photon sphere, with pressure measured in units of the flat gas pressure at the reference temperature. The ordering of the curves reverses.}{fig:gas}

\begin{table}[t]
\centering
\caption{Thermal enhancement at three positions. Each entry is divided by the corresponding value at infinity. The energy density follows the pressure, and the heat capacity follows the entropy density.}
\label{tab:gas}
\begin{ruledtabular}
\begin{tabular}{cccccc}
&\multicolumn{2}{c}{$1.001\,r_+$}&\multicolumn{2}{c}{$r_{\ph}$}& $100M$\\
$a$&$10^{-6}P/P_\infty$&$10^{-4}s/s_\infty$&$P/P_\infty$&$s/s_\infty$&$P/P_\infty$\\
\hline
0 &1.0020&3.1670&9.000&5.196&1.04123\\
0.15 &1.2874&3.8220&10.000&5.623&1.04115\\
0.30 &2.1137&5.5436&11.957&6.430&1.04107\\
0.42 &7.8800&14.873&16.272&8.102&1.04101
\end{tabular}
\end{ruledtabular}
\end{table}

\subsection{Pressure at a fixed radius and at the photon sphere}

For a common $T_\infty$ and $r>2M$, Eqs.~\eqref{eq:pressure} and \eqref{eq:entropy} give $P/P_{\Sch}=(f_{\Sch}/f)^2$ and $s/s_{\Sch}=(f_{\Sch}/f)^{3/2}$. Both ratios are below unity. At $r=3M$, for instance, $P/P_\infty$ decreases from $9$ to $4.924$ as $a$ increases from zero to $0.42$. For measurements tied to the geometry, the displacement of the measurement point can reverse this ordering.

\textit{Vicinity of the horizon.} At $r=(1+\delta)r_+$ with $\delta\ll1$, $f=4\pi T_H r_+\delta+O(\delta^2)$. The pressure increases as $\delta^{-2}$ and the entropy density as $\delta^{-3/2}$. Table~\ref{tab:gas} uses $\delta=10^{-3}$, as in Ref.~\cite{mdrBumblebee}. At fixed small proper distance $\ell_{\rm p}$ from a simple horizon one instead finds $\sqrt f\simeq 2\pi T_H\ell_{\rm p}$. For $T_\infty=T_H$ the leading proper temperature is $1/(2\pi\ell_{\rm p})$ for all widths~\cite{thBrick,ncHBAR}. The shell description keeps a finite inner radius when computing integrated quantities.

\textit{Photon sphere.} Let $F_{\ph}=F(c_{\ph},a)$. A measurement that follows the orbit involves two terms,
\begin{equation}
 \frac{\dd\ln P_{\ph}}{\dd a}
 =-\frac{2F_a(c_{\ph},a)}{F_{\ph}}
   -\frac{4}{c_{\ph}}\frac{\dd c_{\ph}}{\dd a},
 \label{eq:pressuregradient}
\end{equation}
where we used $c_{\ph}F_x=2F_{\ph}$. The first term describes the decrease at fixed radius. The second accounts for the inward motion of the orbit. Near Schwarzschild, $c_{\ph}=3-2\eta/3+O(\eta^2)$, so
\begin{align}
 \frac{P(3M)}{P_\infty}&=9-6\eta+O(\eta^2), \notag\\
 \frac{P_{\ph}}{P_\infty}&=9+2\eta+O(\eta^2).
 \label{eq:opposite}
\end{align}
The displacement of the photon sphere contributes $8\eta$ and reverses the sign of the correction.

This ordering persists throughout the nonextremal family. Indeed, $H_a=3u_a-xu_{xa}<0$ since $u_a=-4x^3/[\pi(x^2+a^2)^2]$. At the outer root $H_x<0$, In this regard, $\dd c_{\ph}/\dd a<0$. The orbit equation gives $3F_{\ph}=1-2u_x(c_{\ph},a)$. The derivative $u_x=4ax^2/[\pi(x^2+a^2)^2]$ increases with $a$ at fixed $x>\sqrt3\,a$ and increases further as the orbit moves inward. Figure~\ref{fig:gas} illustrates the reversal, with $P_0=C_*T_0^4$ at a reference temperature $T_0$.

The same argument connects the pressure to the comparison at equal shadow size. Since $F_{\ph}=r_{\ph}^2/b_c^2$, we have $P_{\ph}/P_\infty=(b_c/r_{\ph})^4$. For equal $b_c$ and $T_\infty$, Eq.~\eqref{eq:bounds} implies
\begin{equation}
 \frac{P_{\ph}}{P_{\ph}^{\RN}}=
 \left(\frac{c_{\RN}}{c_{\ph}}\right)^4<1 .
\end{equation}
For the pair in Fig.~\ref{fig:matchedWaves}, the pressure ratios to $P_\infty$ are $15.088$ and $15.783$. The Lorentzian black hole has the larger horizon area and the lower radiation pressure at its own photon sphere.

\textit{Asymptotic region.} At large $x$ one obtains
\begin{align}
 \frac{P}{P_\infty}&=1+\frac4x+\frac{12-2\eta}{x^2}+O(x^{-3}),\\
 \frac{s}{s_\infty}&=1+\frac3x+\frac{15-3\eta}{2x^2}+O(x^{-3}).
\end{align}
The $1/x$ contribution is common to all widths. Asymptotic flatness fixes the same Stefan--Boltzmann limit for each curve.

\subsection{Diffusion and thermal conduction}

Let $\ell_{\rm mfp}$ be the proper mean free path in a weakly interacting gas. The local kinetic estimates for the diffusion coefficient and conductivity are $D_{\loc}=\ell_{\rm mfp}/3$ and $\kappa_{\rm th}=c_V\ell_{\rm mfp}/3$, respectively. For the same proper mean free path, $\kappa_{\rm th}/\kappa_{\rm th,\Sch}=(f_{\Sch}/f)^{3/2}$. Over a region where $f$ varies slowly, converting the radial variance and elapsed proper time to $r$ and $t$ gives $D_r=f^{3/2}D_{\loc}$.

A static observer has proper acceleration $f'/(2\sqrt f)$. To first order in the departure from equilibrium the radial heat flux reads~\cite{thEckart,thKarolinski}
\begin{align}
 J^{\hat r}&=-\kappa_{\rm th}\left(\sqrt f\,\partial_r T_{\loc}
+\frac{f'}{2\sqrt f}T_{\loc}\right)\notag\\
 &=-\kappa_{\rm th}\,\partial_r(\sqrt f\,T_{\loc}).
\end{align}
The acceleration term cancels the proper temperature gradient in equilibrium. A gradient of the redshifted temperature drives the heat current. For comparison, the coordinate prescription of Ref.~\cite{mdrBumblebee} uses $v_\gamma=f$ and a coordinate mean free path $\ell_r$. It gives $D_r=f\ell_r/3$ and $\kappa_r=4C_*T_\infty^3\ell_r/f^2$ with the isotropic radial count. For $\ell_r=\sqrt f\,\ell_{\rm mfp}$ the two diffusion coefficients coincide.

\subsection{Generalized uncertainty principle}

An additional modification of the spectrum can be introduced through the proper momentum measure $\dd^3p_{\rm loc}/(1+\lambda p_{\rm loc}^2)^3$~\cite{thChang,mdrBumblebee}. The parameter $\lambda\geq0$ has dimensions of area and is independent of $\Theta$. For a massless gas $p_{\rm loc}=E/\sqrt f$, so both number and energy spectra acquire the factor
\begin{equation}
 \mathcal U_\lambda(E)=
\frac{\mathcal U(E)}{(1+\lambda E^2/f)^3}.
\end{equation}
In the radial prescription the corresponding factor would be $(1+\lambda E^2/f^2)^{-3}$. The proper momentum places the new scale in the observer's frame. Put $v=\lambda T_{\loc}^2$. The modified maximum satisfies
\begin{equation}
 \frac3z-\frac1{1-\e^{-z}}-\frac{6vz}{1+vz^2}=0 .
\end{equation}
Figure~\ref{fig:gup} compares the two spectra at $3M$ for $\lambda T_\infty^2=0$ and $0.01$. In the latter case the peak moves from $z=2.0321$ in Schwarzschild to $2.1565$ at $a=0.42$. The decrease of $T_{\loc}$ at that radius weakens the suppression at high energies.

\figtwo{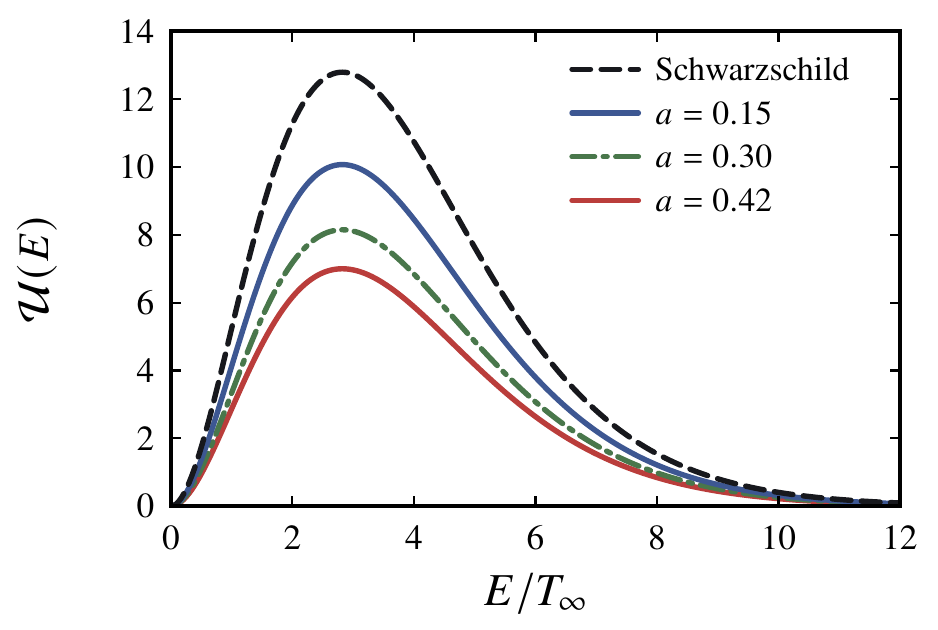}{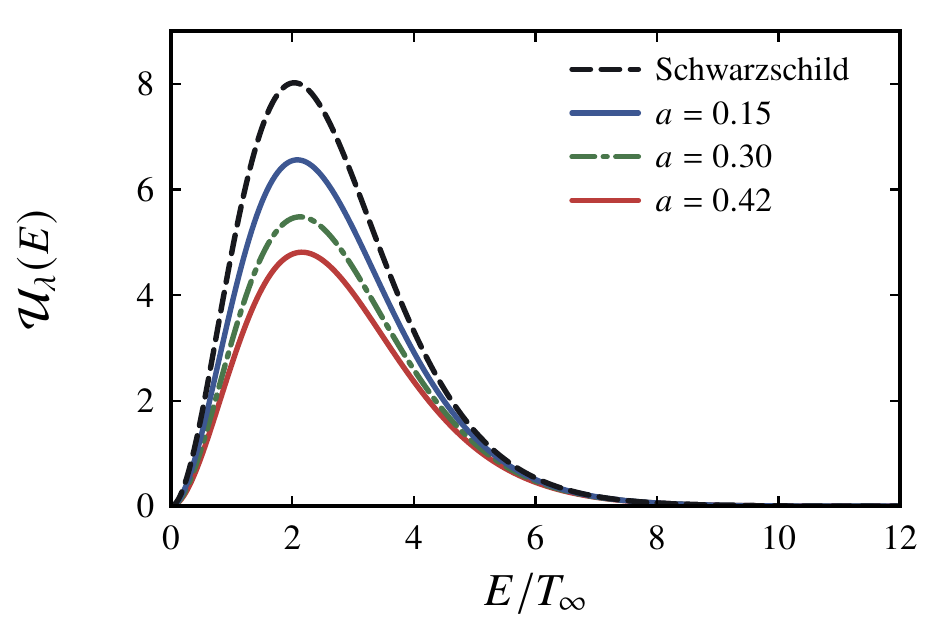}{Spectral energy density at three gravitational radii. (i) Standard momentum measure and (ii) deformed proper momentum measure with a dimensionless deformation of 0.01 at infinity.}{fig:gup}

For $v\ll1$, expanding the logarithm of the partition function with the deformed measure yields
\begin{align}
 P_\lambda &= C_*T_{\loc}^4\left(1-\mathcal B v+O(v^2)\right),\\
 u_\lambda &= C_*T_{\loc}^4\left(3-5\mathcal B v+O(v^2)\right),\\
 s_\lambda &= C_*T_{\loc}^3\left(4-6\mathcal B v+O(v^2)\right),\\
 c_{V,\lambda}&=C_*T_{\loc}^3\left(12-30\mathcal B v+O(v^2)\right),
\end{align}
where $\mathcal B=24\pi^2/7$. The factors follow from $s_\lambda=\partial P_\lambda/\partial T_{\loc}$ and $u_\lambda=T_{\loc}s_\lambda-P_\lambda$. The parameter that controls the first correction to the heat capacity is $5\mathcal B v/2$. For the spectra in Fig.~\ref{fig:gup}(ii) it exceeds unity. We therefore use the full measure for these parameters. Differentiating the energy density under the integral at fixed $\lambda$ gives
\begin{equation}
 c_{V,\lambda}=\frac{g_*T_{\loc}^3}{2\pi^2}
 \int_0^\infty\frac{z^4\e^z\,\dd z}
 {(\e^z-1)^2(1+vz^2)^3}>0 .
 \label{eq:heatpositive}
\end{equation}
At $r=3M$ and $\lambda T_\infty^2=0.01$, the ratio $c_{V,\lambda}/c_V$ is $0.307$ in Schwarzschild and $0.375$ at $a=0.42$. The smaller local temperature at fixed $r$ reduces the effect of the deformed measure.

For comparison with the localization estimate of Refs.~\cite{thAdler,mdrBumblebee}, saturate $2\Delta x\Delta p=1+\lambda(\Delta p)^2$ and choose $\Delta x=(4\pi T_H)^{-1}$ so that $\Delta p/(2\pi)$ recovers $T_H$ as $\lambda\to0$. The root continuous at $\lambda=0$ gives
\begin{equation}
 T_{\rm est}=\frac{2T_H}{1+\sqrt{1-16\pi^2\lambda T_H^2}}
 =T_H\left[1+4\pi^2\lambda T_H^2+\cdots\right].
\end{equation}
The estimate requires $16\pi^2\lambda T_H^2\leq1$. For Schwarzschild the relative correction is $\lambda/(16M^2)$. This prescription concerns a localization scale. The geometric temperature in Table~\ref{tab:geo} follows directly from the surface gravity.

\section{Massive scalar resonances and the discrete Casimir contribution}
\label{sec:cas}
\subsection{Weak binding and fine structure}

For $\mu>0$ one can impose ingoing behavior at the future horizon and decay at infinity in Eq.~\eqref{eq:kg}. The associated frequencies are complex~\cite{vacDolan,vacBarranco,vacFuruhashi,vacVieira}. For $\alpha=M\mu\ll1$ the resonances are narrow. We denote their real parts by $\omega_{n\ell}$, where $n=n_r+\ell+1$ and $n_r$ is the radial quantum number. Following Refs.~\cite{vacMuniz,mdrBumblebee}, we examine the discrete spectral contribution in this limit. Comparing individual levels with Schwarzschild before summation isolates the effect of smearing.

With $R=\psi_\ell/r$ and $\xi=\mu\alpha r$, the radial equation becomes
\begin{align}
 -\frac{\alpha^2}{\xi^2}\frac{\dd}{\dd\xi}
 \left(\xi^2 f\frac{\dd R}{\dd\xi}\right)
 +\left[1+\frac{\alpha^2\ell(\ell+1)}{\xi^2}\right]R
 =\frac{\omega^2}{\mu^2 f}R .
 \label{eq:bound}
\end{align}
At the Bohr scale, $f=1-2\alpha^2/\xi+\eta\alpha^4/\xi^2+\cdots$. Write $\omega/\mu=1+e_n\alpha^2+d_{n\ell}\alpha^4+\cdots$. The first equation is the Coulomb problem with potential $-1/\xi$, so $e_n=-1/(2n^2)$. The normalized outer solution is
\begin{align}
 R_{n\ell}(\xi)={}&\frac{2}{n^2}\sqrt{\frac{(n-\ell-1)!}{(n+\ell)!}}\, \e^{-\xi/n}\left(\frac{2\xi}{n}\right)^\ell \times L_{n-\ell-1}^{2\ell+1}(2\xi/n),
\end{align}
where $L_j^k$ denotes the associated Laguerre polynomial.

We take $\alpha\to0$ at fixed $a<a_{\rm e}$. In the overlap $M\ll r\ll\mu^{-1}$, the regular static monopole satisfies $(r^2fR')'=0$ and is constant. It therefore induces no real $1/r$ term at this order. For $\ell\geq1$, the decaying inner multipole enters the outer solution at the Bohr radius with a relative factor of order $(M\mu\alpha)^{2\ell+1}$.

At the next order, the expectation value in a normalized hydrogenic state gives
\begin{align}
 d_{n\ell}={}&-\frac{e_n^2}{2}-2e_n\langle\xi^{-1}\rangle
 -\frac{4-\eta}{2}\langle\xi^{-2} -\int_0^\infty \xi\,|\partial_\xi R|^2\,\dd\xi .
 \label{eq:coeff}
\end{align}
We use $\int \xi^2|R|^2\dd\xi=1$, $\langle\xi^{-1}\rangle=n^{-2}$ and $\langle\xi^{-2}\rangle=2/[n^3(2\ell+1)]$. The last integral equals $\langle\xi^{-2}\rangle-n^{-4}$. Substitution yields
\begin{align}
 \frac{\omega_{n\ell}}{\mu}={}&1-\frac{\alpha^2}{2n^2}
 +\alpha^4\left[\frac{15}{8n^4}
 -\frac{6-\eta}{n^3(2\ell+1)}\right]+o(\alpha^4).
 \label{eq:spectrum}
\end{align}
The Schwarzschild coefficients agree with the scalar spectrum of Baumann \textit{et al.}~\cite{vacBaumann}. The $\eta$ term also follows by treating $\mu\eta M^2/(2r^2)$ as a perturbation. It coincides with the contribution of the squared charge to the far radial equation for a neutral scalar~\cite{vacBao}.

Smearing raises the real part of each level and leaves the leading binding energy unchanged. For $n=2$ the monopole rises by $\mu\eta\alpha^4/8$, while the dipole rises by $\mu\eta\alpha^4/24$. For any two adjacent values of $\ell$ at a common $n$, the splitting divided by its Schwarzschild value is $1-\eta/6$ to leading order. At $a=0.30$ this corresponds to a reduction of $12.73\%$.

For the neutral scalar in the charged geometry, $s_Q$ replaces $\eta$ at this order. For equal masses and shadows, Eq.~\eqref{eq:bounds} then gives
\begin{equation}
 \frac{\omega_{n\ell}-\omega_{n\ell}^{\RN}}{\mu}
 =\frac{(\eta-s_Q)\alpha^4}{n^3(2\ell+1)}+o(\alpha^4).
\end{equation}
The leading shift is positive. The shadow fixes the optical potential at its maximum, whereas the bound state samples the $1/r^2$ correction at much larger radii.

\subsection{Zero point energy and area derivative}

Let $\Delta$ denote the Lorentzian value minus the Schwarzschild value at fixed $M$ and $\mu$. Summing the order $\alpha^4$ shift over a shell gives
\begin{equation}
 \sum_{\ell=0}^{n-1}(2\ell+1)\Delta\omega_{n\ell}
 =\frac{\mu\eta\alpha^4}{n^2}.
 \label{eq:shell}
\end{equation}
The azimuthal multiplicity cancels the denominator $2\ell+1$. The sum of these coefficients is absolutely convergent. Defining $\mathcal D=\mu\eta\alpha^4\zeta(2)$, we obtain at this order
\begin{equation}
 \Delta E_0=\frac{\mathcal D}{2}
 =\frac{\pi^2}{12}\mu\eta\alpha^4 .
 \label{eq:zero}
\end{equation}
Truncation after $N$ shells leaves a fractional remainder below $1/[N\zeta(2)]$. This subtraction compares the real parts of narrow resonances with common quantum numbers. A renormalized vacuum energy of the entire field also contains continuum and local contributions~\cite{vacGraham}.

The relation to the zeta prescription in Refs.~\cite{vacMuniz,mdrBumblebee} can be made explicit. Summing Eq.~\eqref{eq:spectrum} at fixed $n$ gives $\mu[n^2-\alpha^2/2+(\eta-33/8)\alpha^4/n^2]$ to the displayed order. Using $\zeta(-2)=0$ and $\zeta(0)=-1/2$, the formal discrete finite part reads
\begin{equation}
 E_0^\zeta=\frac{\mu\alpha^2}{8}
 +\frac{\mu\alpha^4}{2}\left(\eta-\frac{33}{8}\right)\zeta(2).
\end{equation}
Subtracting the Schwarzschild expression cancels both common terms and yields Eq.~\eqref{eq:zero}. The leading Bohr spectrum by itself is insensitive to the distribution at fixed ADM mass.

For the response to a change in horizon area, keep $b$ and $\mu$ fixed. Then $\mathcal D\propto M^3$ and $\dd r_+/\dd M=1/[Mf'(r_+)]$ since the mass function is linear in $M$. The area derivative of the relative energy along this family of metrics is
\begin{equation}
 \tau_{\rm rel}\equiv\left.\frac{\dd\Delta E_0}{\dd A_+}\right|_{b,\mu}
=\frac{3\mathcal D f'(r_+)}{16\pi r_+}.
 \label{eq:tension}
\end{equation}
For comparison the leading absolute Schwarzschild term gives $\mu^3/(128\pi)$. Figure~\ref{fig:energy} shows the leading coefficient of the relative response. It tends to zero as the outer horizon approaches a double root, with the weak binding limit taken first.

\figtwo{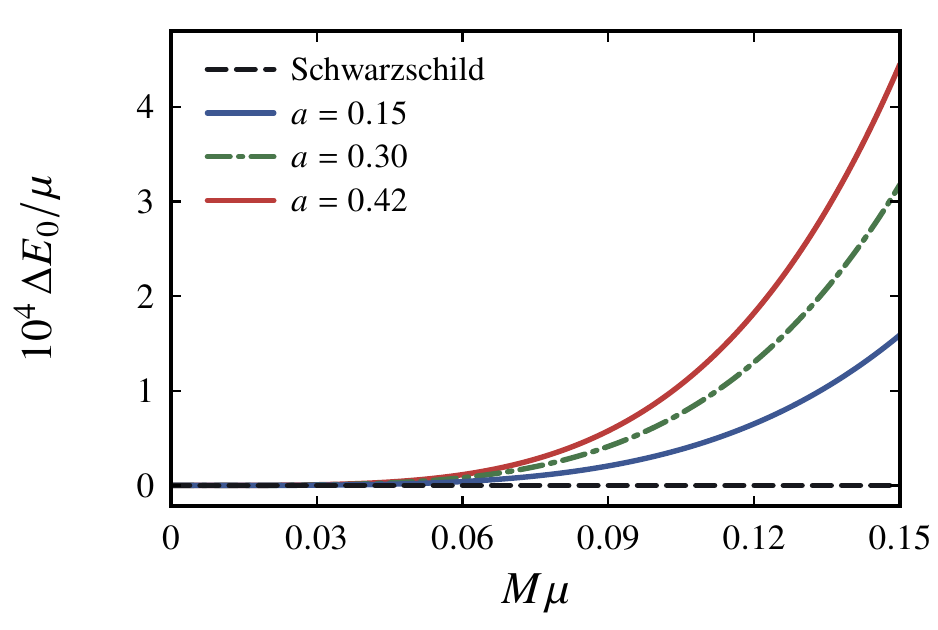}{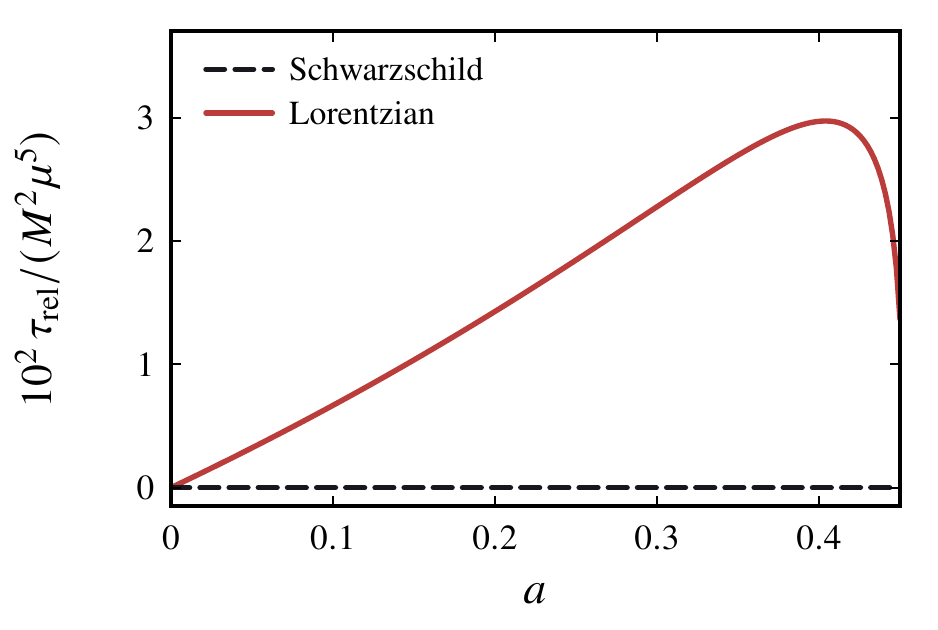}{Contribution of the narrow scalar resonances relative to Schwarzschild. (i) Zero point energy as a function of the gravitational coupling at fixed dimensionless widths. (ii) Area derivative taken at fixed physical smearing length and scalar mass.}{fig:energy}

\subsection{Finite temperature}

Let us consider that $T$ denote the temperature conjugate to the Killing energy. For each resonance use the oscillator free energy $g_T(\omega)=\omega/2+T\ln(1-\e^{-\omega/T})$. At fixed $y=\mu/T$ the leading difference of the mode sums is $\mathcal D\,g_T'(\mu)$. With $N_y=(\e^y-1)^{-1}$ and $B_y=N_y(1+N_y)$, the thermal parts of the Helmholtz free energy and internal energy are
\begin{align}
 \Delta F_{\thm}&=\mathcal D N_y,\\
 \Delta U_{\thm}&=\mathcal D\left(N_y-yB_y\right).
\end{align}
The total changes in $F$ and $U$ each include the additional term $\mathcal D/2$. For comparison, applying the same zeta prescription to the thermal sum before subtraction gives, through order $\alpha^4$,
\begin{align}
 F_{\thm}^\zeta={}&\frac{\mu\alpha^2}{4}N_y +\mu\alpha^4\zeta(2)\left[
 \left(\eta-\frac{33}{8}\right)N_y-\frac{y B_y}{8}\right].
\end{align}
The first term follows from $\zeta(0)$. The last term comes from the square of the Coulomb shift and is common to both geometries. Differentiating the difference at fixed background gives
\begin{align}
 \Delta S&=-\frac{\mathcal D}{\mu}y^2B_y,\\
 \Delta C_V&=\frac{\mathcal D}{\mu}y^2B_y \left[2-y(1+2N_y)\right].
\end{align}
The signs in Fig.~\ref{fig:thermal} have a simple origin. Raising the oscillator frequencies reduces their occupation at fixed temperature. In particular, $y\coth(y/2)>2$ implies a smaller heat capacity for the Lorentzian spectrum.

At high temperature $\Delta U_{\thm}\to-\mathcal D/2$, $\Delta S\to-\mathcal D/\mu$ and $\Delta C_V\sim-\mathcal D y^2/(6\mu)$. The zero point contribution cancels the constant term in the total energy difference. For $1\ll y\ll\alpha^{-2}$, all thermal differences are exponentially suppressed. At temperatures comparable to the binding energy the occupation factor in the linear response is evaluated at each $\omega_{n\ell}^{\Sch}$ before summing Eq.~\eqref{eq:shell}. Notice that, throughout this section, the entropy and heat capacity differences refer only to the discrete spectral approximation.

\figfour{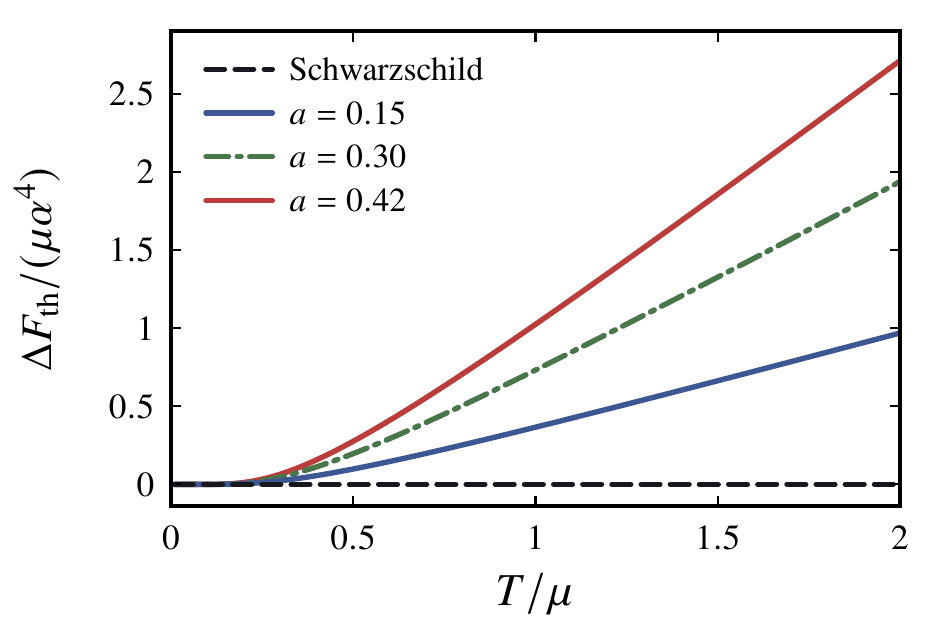}{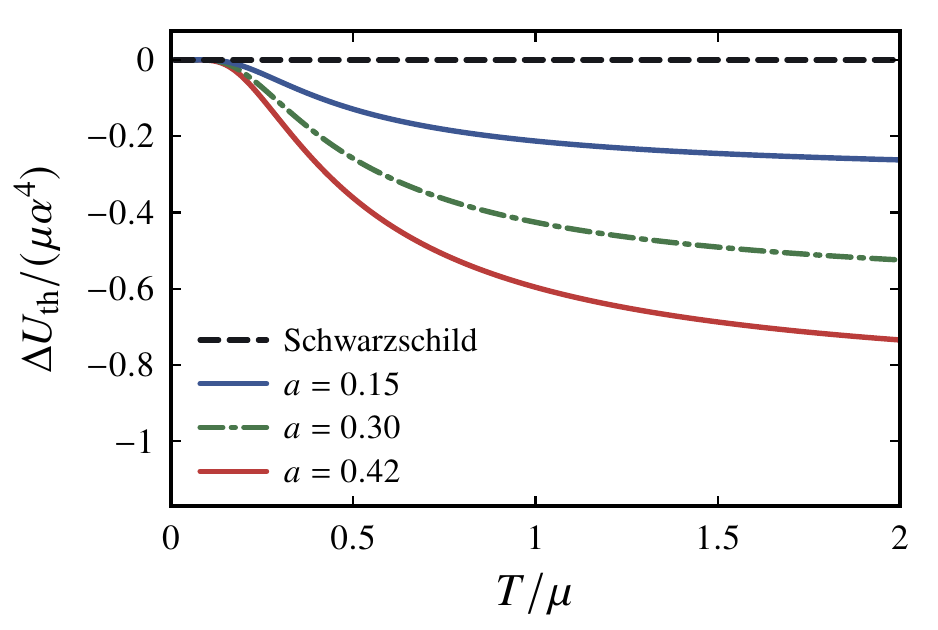}{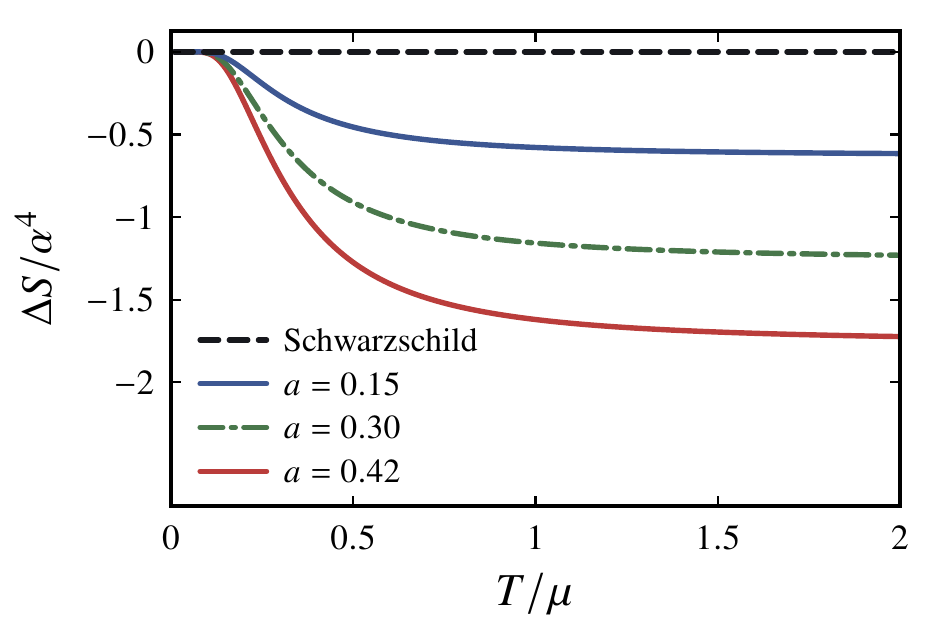}{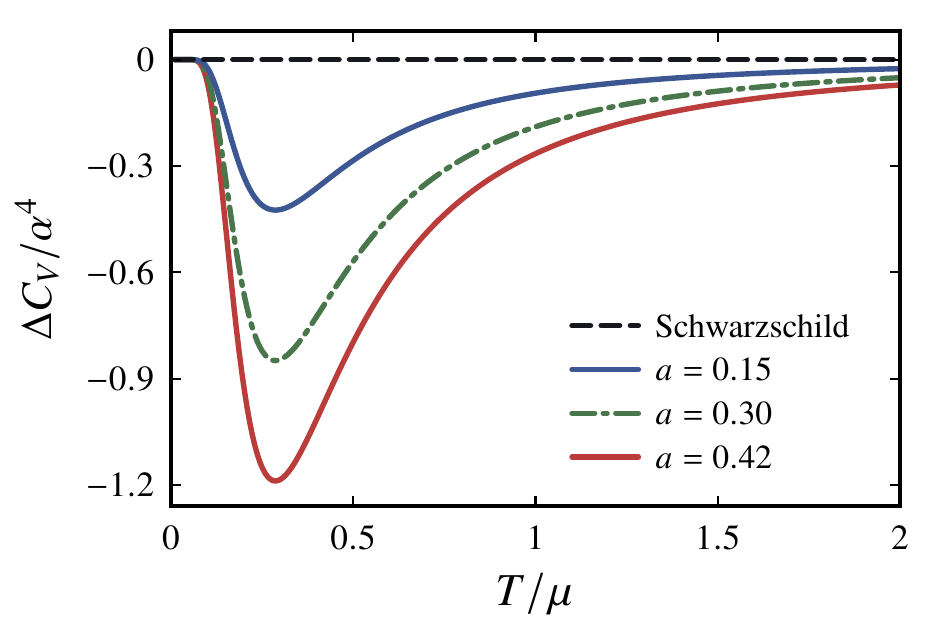}{Changes relative to Schwarzschild at leading order in weak binding. (i) Thermal free energy, (ii) thermal internal energy, (iii) entropy and (iv) heat capacity of the narrow scalar resonances. The dashed line represents zero difference.}{fig:thermal}

\section{Conclusions}

We investigated the motion of test particles, scalar absorption and thermal effects in the spacetime of a Lorentzian mass distribution. For equal ADM masses and shadows, we proved that the Lorentzian black hole had a larger horizon than its Reissner--Nordstr\"om counterpart. The relative excess in the zero frequency scalar absorption cross section increased monotonically with the smearing width and approached $45.71\%$ as the charged solution approached extremality.

The finite frequency comparison revealed a different ordering. At $a=0.40$ the Lorentzian excess was $26.59\%$ in the zero frequency limit. The absorption difference changed sign at $M\omega\simeq0.08476$ and again at $0.23762$. The monopole governed the first crossing. At the second, the dipole compensated for the remaining monopole difference. The same pair had different photon sphere radii, which reduced the pressure at the Lorentzian photon sphere by $4.40\%$ at a common temperature at infinity.

For simultaneous emission at a common radius, both the photon and the massive particle in Table~\ref{tab:geo} arrived earlier as the smearing width increased. The photon gained more time, so the interval between arrivals increased. In the screened interaction model, the first zero of the Born amplitude moved to higher momentum transfer and left the angular range accessible at the chosen incident energy.

The choice of the measurement point also affected the thermal comparison. At a common temperature at infinity, the pressure at $3M$ fell from $9$ to $4.924$ times its asymptotic value between Schwarzschild and $a=0.42$. At the respective photon spheres the same ratio rose from $9$ to $16.272$. The motion of the orbit accounted for this reversal.

Finally, the first smearing correction to the weakly bound scalar frequencies appeared in the fine structure. The shift was largest for the monopole at a given principal quantum number. Summation over the angular multiplicities left a factor $1/n^2$. This yielded a finite coefficient at order $\alpha^4$ in the difference of the discrete zero point energies and in the corresponding thermal corrections.

\section*{Acknowledgments}
A. A. Ara\'ujo Filho acknowledges support from the Conselho Nacional de Desenvolvimento Cient\'ifico e Tecnol\'ogico (CNPq), grant No.~150223/2025-0. This work by A. F. Santos is partially supported by National Council for Scientific and Technological Development - CNPq project No. 312406/2023-1. B. Santos thanks CAPES for financial support.

\section*{Data availability}
The analytical expressions and numerical results are presented in the article. The \textit{Mathematica} programs and numerical tables used to generate the figures are available from the authors upon reasonable request.

\appendix
\section{Growth of the area ratio for equal shadows}

\label{app:mono}

We show that $h/h_{\RN}$ increases along the sequence of matched pairs. For brevity, write $c=c_{\ph}$ and $d=c_{\RN}$ in this appendix. For $0<a<a_*$ we have $c>d\geq2$, $h>h_{\RN}>1$ and $a<1/2$. Define
\begin{equation}
 \mathcal W(x)=\frac{x^4}{B^2}-x^2+2x .
\end{equation}
The two stationary orbit conditions give $\mathcal W'(c)=\mathcal Q'(c)$ and $\mathcal W'(d)=0$. For $x\geq d$, $\mathcal W''(x)\geq \mathcal W''(d)=4-6/d\geq1$. It follows that
\begin{align}
 c-d&\leq\mathcal Q'(c)=\frac{32}{\pi}
\int_0^{a/c}\frac{t^2\,\dd t}{(1+t^2)^3}
<\frac{32a^3}{3\pi c^3}.
\end{align}
Multiplication by $c+d<2c$ gives $c^2-d^2<a^2$.

A second bound follows from the decrease of $u_x$ outside the horizon. With $u(h)=h/2$, we have
\begin{align}
 H(3h/2)&=3\int_h^{3h/2}
 [u_x(x,a)-u_x(3h/2,a)]\,\dd x>0 .
\end{align}
In this regard, $c>3h/2$ and $d^2>c^2-a^2>2h^2$. Together the two bounds give $a^2(d^2-h^2)>h^2(c^2-d^2)$.

Differentiating the common maximum $B^{-2}$ eliminates the derivatives of the two orbit radii. We obtain
\begin{align}
 \frac{\dd s_Q}{\dd a}
 &=\frac{8}{\pi}\left(\frac{d^2}{c^2+a^2}\right)^2\notag\\
 &>\frac{8}{\pi}\left(\frac{h^2}{h^2+a^2}\right)^2
 =\mathcal Q_a(h,a).
 \label{eq:slope}
\end{align}
The horizon equations now imply
\begin{align}
 -\frac{\dd h_{\RN}}{\dd a}
 &=\frac{\dd s_Q/\dd a}{2(h_{\RN}-1)} \notag\\
 &>\frac{\mathcal Q_a(h,a)}{2(h-1)+\mathcal Q_x(h,a)}
 =-\frac{\dd h}{\dd a}>0 .
\end{align}
Since $h>h_{\RN}$, the ratio $h/h_{\RN}$ increases strictly. At $a_*$ the charged photon sphere reaches $d=2$. Equation~\eqref{eq:slope} gives the finite slope $s'_*$ used in Eq.~\eqref{eq:edge}.

\section{Numerical solution of the radial equation}

\label{app:num}

We performed the numerical calculations and generated the curves with \textit{Mathematica}. We typeset the figure labels with \LaTeX{}. For a nonzero width, the interval between $a y_{\rm e}$ and $2.1$ brackets the outer root. We solved Eq.~\eqref{eq:photon} for the exterior maximum and used the resulting $h$ and $c_{\ph}$ in the two area limits.

Set $w=M\omega$, $\dd x_*/\dd x=1/F$ and $W=\ell(\ell+1)/x^2+F_x/x$. Factoring $\psi_\ell=\e^{-\ii w x_*}P(x)$ gives
\begin{equation}
 FP''+(F_x-2\ii w)P'-WP=0 ,
\end{equation}
where derivatives in this appendix are with respect to $x$. At the horizon $P(h)=1$ and
\begin{align}
 P'(h)&=\frac{W(h)}{F_x(h)-2\ii w},\\
 P''(h)&=\frac{W_x(h)+[W(h)-F_{xx}(h)]P'(h)}{2F_x(h)-2\ii w}.
\end{align}
We initialized the quadratic series at $x=h+10^{-5}$ and integrated $\psi_\ell$ and $F\psi_\ell'/w$ up to $wx=80$. The phase at the initial point may be set to zero since only the moduli of the amplitudes enter Eq.~\eqref{eq:sigma}.

At the matching point let $z=1/(wx)$ and expand the ingoing solution as $\e^{-\ii w x_*}\sum_{n=0}^{N}c_n z^n$, with $c_0=1$. Writing $F=\sum_j F_j z^j$ yields
\begin{align}
 2\ii(n+1)c_{n+1}={}&\ell(\ell+1)c_n\notag\\
 &-n\sum_{j=0}^{n}(n+1-j)F_j c_{n-j}.
\end{align}
The outgoing solution is its complex conjugate. We matched both the field and its derivative with $N=14$ and summed up to $\ell=10$. The four widths and 80 frequencies per width cover $0.015\leq w\leq0.8$. The largest absolute flux residual $|1-\Gamma_\ell-|A_\ell^{\rm out}/A_\ell^{\rm in}|^2|$ was $6.43\times10^{-11}$ to three significant figures.

We repeated the calculation with an initial offset of $3\times10^{-6}$, $wx=120$, $N=18$, $\ell_{\max}=12$ and tighter integration tolerances. The maximum relative change of $\sigma_{\absb}$ was below $6.4\times10^{-11}$. The two additional partial waves contributed less than $4.4\times10^{-24}$ of the total on this grid. A separate calculation at $w=10^{-6}$ reproduced the limiting horizon areas within a relative difference of $6.3\times10^{-6}$.

For Fig.~\ref{fig:matchedWaves}, we fixed the charge using Eq.~\eqref{eq:rnmatch} before integrating either spectrum. We used 112 frequencies from $10^{-6}$ to $0.8$ for each geometry. The largest flux residual was $1.42\times10^{-10}$. Repeating the calculation at the higher resolution changed the cross sections by less than $1.3\times10^{-10}$ in relative terms. We bracketed the first two crossings in $[0.080,0.085]$ and $[0.235,0.240]$ and solved $\delta\sigma=0$ by direct integration at each trial frequency.

As a further check, we evolved the regular field itself. With $y=\ln(x-h)$ and $J_P=F P'$, the equations are
\begin{align}
 \frac{\dd P}{\dd y}&=\frac{\e^y}{F}J_P,\qquad
 \frac{\dd J_P}{\dd y}&=\e^y\left(WP+\frac{2\ii w}{F}J_P\right).
\end{align}
Starting at $x-h=10^{-7}$, we matched at $wx=100$ with $N=16$ and retained $\ell\leq8$. At $w=0.05$, $0.10$ and $0.30$ the two formulations agreed within $1.3\times10^{-10}$ in relative terms for both metrics.

\section{Weak field expansion of the screened amplitude}

\label{app:tail}

In the outer part $r\geq R$ of the integral, let $R\gg M,b$ and $\mu M\ll1$. Expanding Eq.~\eqref{eq:yuk} to first order in the perturbation of $f$ gives
\begin{align}
 \frac{4\pi r V_\mu}{g\,\e^{-\mu r}}
 &=1+\left(4-\mu r\right)\frac{M}{r} +\left(\frac{\mu r}{2}-2\right)
\frac{\eta M^2}{r^2}+\cdots .
 \label{eq:weaktail}
\end{align}
The first term proportional to $M$ agrees with the Schwarzschild expansion of Ref.~\cite{mdrBumblebee}. For a systematic expansion through $M^2$ at fixed $a$, the common second order term $[12-11\mu r/2+(\mu r)^2/2]M^2/r^2$ is added to Eq.~\eqref{eq:weaktail}. It cancels in the difference at that order.

Define $s_q=\mu-\ii q$ and $\mathcal I_j=\operatorname{Im}[s_q^{j-1}\Gamma(1-j,s_q R)]$, equivalently $\mathcal I_j=\int_R^\infty r^{-j}\e^{-\mu r}\sin(qr)\,\dd r$. Keeping the terms displayed in Eq.~\eqref{eq:weaktail}, the outer amplitude is
\begin{align}
 \mathcal A_{\rm B}^{>R}=-\frac{g m_e}{2\pi q}
 \bigg[&\mathcal I_0+M(4\mathcal I_1-\mu\mathcal I_0) +\eta M^2\left(\frac{\mu}{2}\mathcal I_1-2\mathcal I_2\right)
 \bigg].
\end{align}
A finite $R$ keeps the expansion within its domain of validity. For the numerical results we used the full expression~\eqref{eq:A} over the entire exterior, including the moving lower endpoint.

For $\mu M=1$ we changed variables to $t=\ln(x-h)$ and integrated from $-18$ to $\ln72$ using 1536 Simpson subintervals. The momentum grid has spacing $\Delta(qM)=0.0025$. Comparing with 768 radial subintervals on $[-15,\ln60]$ and twice the momentum spacing changed $\sigma_{\rm B}/(4\pi L^2)$ by less than $1.4\times10^{-9}$ in absolute value. Independent adaptive quadrature of the form factor at $qM=0$, $0.5$, $1.2$ and $2$ agreed within $3\times10^{-15}$ in units of $L$.

\bibliography{main}
\end{document}